\documentclass[11pt,a4paper]{article}

\usepackage[T1]{fontenc}
\usepackage{lmodern}
\usepackage[a4paper,top=24mm,bottom=25mm,left=26mm,right=26mm,footskip=13mm]{geometry}
\usepackage{microtype,amsmath,amssymb,amsthm,mathtools}
\usepackage{graphicx,xcolor,tikz,caption}
\usetikzlibrary{arrows.meta,calc,positioning}
\usepackage[numbers,square,sort&compress]{natbib}
\definecolor{ink}{HTML}{182E40}
\definecolor{link}{HTML}{183D72}
\definecolor{blue}{HTML}{176EA0}
\definecolor{rust}{HTML}{AA481B}
\definecolor{pine}{HTML}{096B5D}
\definecolor{grey}{HTML}{51616B}
\usepackage[colorlinks=true,linkcolor=link,citecolor=link,urlcolor=link,
 pdfauthor={Yunguang Han},bookmarksnumbered=true]{hyperref}
\newcommand{\titlesubject}{Self-testing all pure entangled states}
\newcommand{\titlesetting}{in a standard Bell experiment}
\newcommand{\papertitle}{\titlesubject\space\titlesetting}
\newcommand{\displaytitle}{\titlesubject\\\titlesetting}

\newcommand{\contact}{\href{mailto:hanyunguang@nuaa.edu.cn}{hanyunguang@nuaa.edu.cn}}

\hypersetup{pdftitle={\papertitle},pdfdisplaydoctitle=true,bookmarksopen=true,bookmarksopenlevel=1}
\renewcommand{\thesection}{\Roman{section}}
\renewcommand{\thesubsection}{\thesection\Alph{subsection}}
\makeatletter
\newif\ifappendices
\renewcommand{\@seccntformat}[1]{%
 \ifnum\csname c@secnumdepth\endcsname>0\relax
 \ifcsname format@#1\endcsname\csname format@#1\endcsname\else\csname the#1\endcsname.\quad\fi\fi}
\newcommand{\format@section}{\ifappendices Appendix~\thesection.\enspace\else\thesection.\enspace\fi}
\newcommand{\format@subsection}{\ifappendices\thesubsection.\enspace\else\Alph{subsection}.\enspace\fi}
\renewcommand\section{\@startsection{section}{1}{\z@}%
  {-3.2ex \@plus -.8ex \@minus -.4ex}{1.55ex \@plus .25ex}{\centering\large\bfseries}}
\renewcommand\subsection{\@startsection{subsection}{2}{\z@}%
  {-2.7ex \@plus -.7ex \@minus -.3ex}{1.05ex \@plus .2ex}{\normalsize\bfseries}}
\makeatother
\newtheoremstyle{statement}{8pt plus 2pt}{8pt plus 2pt}{\normalfont}{}{\bfseries}{.}{.5em}{}
\theoremstyle{statement}
\newtheorem{theorem}{Theorem}
\newtheorem{proposition}{Proposition}
\allowdisplaybreaks[1]
\newcommand{\ket}[1]{\lvert#1\rangle}
\newcommand{\bra}[1]{\langle#1\rvert}
\newcommand{\ip}[2]{\langle #1\mid #2\rangle}
\newcommand{\pr}[1]{\ket{#1}\!\bra{#1}}
\newcommand{\id}{\mathbb{I}}
\newcommand{\ii}{\mathrm{i}}
\newcommand{\C}{\mathbb{C}}

\newcommand{\K}{\mathcal K}
\newcommand{\LL}{\mathcal L}
\newcommand{\FF}{\mathcal F}
\newcommand{\BB}{\mathcal B}
\newcommand{\flag}{\mathrm{flag}}

\DeclareMathOperator{\tr}{Tr}
\DeclareMathOperator{\supp}{supp}
\DeclareMathOperator{\ran}{ran}

\newcommand{\calpha}{\mathcal A}
\newcommand{\doi}[2]{\href{https://doi.org/#1}{#2}}
\newcommand{\arxiv}[2]{Preprint at \href{https://arxiv.org/abs/#1}{arXiv:#1} (#2)}

\begin{document}
\pdfbookmark[0]{\papertitle}{start}

\begin{center}
{\LARGE\bfseries \displaytitle\par}
\vspace{9pt}

\begingroup
\renewcommand{\thefootnote}{\fnsymbol{footnote}}
{\large Yunguang Han\footnote{Email: \contact} and Xingyuan Bu\par}
\endgroup
\vspace{4pt}

{\small\itshape
College of Computer Science and Technology,\\
Nanjing University of Aeronautics and Astronautics,
Nanjing 211106, China\par}
\vspace{5pt}

{\small \today\par}
\end{center}
\begin{abstract}
Self-testing certifies a quantum state from correlations between distant laboratories without prior knowledge of the measuring devices. Previous results cover all bipartite pure entangled states and all pure entangled states with one target qubit per party. Here we show that every pure entangled state of finitely many parties in arbitrary finite local dimensions admits a self-test in a standard Bell experiment. No additional observers or auxiliary entanglement are required. In higher dimensions, different partners may probe different subspaces of the same local system. Joint outcomes at two sites relate these subspaces at a third, where common measurement settings reveal interference between levels probed by different partners. For any prescribed finite family of local projective measurements on the reduced supports, we construct a finite Bell experiment whose exact correlations certify the state and the measurements under the same local isometries. The result holds for every finite-dimensional realization and allows a possibly coherent choice of complex conjugation shared within each entangled factor.

\end{abstract}

\section{Introduction}
Given a quantum state and a set of measurements, quantum theory predicts the correlations between outcomes recorded in distant laboratories. Self-testing asks the converse question~\cite{mayers,review}. Can the correlations identify the state even when the observers trust neither the source nor their measuring devices? The singlet provides a striking example. When two observers attain the maximal quantum violation of the Clauser--Horne--Shimony--Holt inequality~\cite{chsh}, every quantum realization of their correlations contains a singlet~\cite{prmax}. Local isometries extract it even when the dimensions of the devices are unknown~\cite{baptista}. Near the quantum maximum, one can also bound the fidelity of the extracted state~\cite{robustepr,kaniewski2016}. Self-testing has found applications in randomness expansion~\cite{millershi} and the verification of quantum computations~\cite{ruv,mckverify}.

How much freedom do the observers have in choosing the state to certify? Every pure entangled state of two qubits admits a self-test, however weak the entanglement~\cite{yangnav,bamps}. Coladangelo, Goh and Scarani extended this result to all bipartite pure entangled states in arbitrary finite dimensions~\cite{cgs}. In their construction, measurements in the two Schmidt bases always yield the same label. Measurements in superposition bases then reveal how the amplitudes associated with different labels combine. For maximally entangled pairs, two settings per observer suffice in every dimension~\cite{satwapSelfTest}.

Some multipartite states, including higher-dimensional Greenberger--Horne--Zeilinger states, also admit common Schmidt labels~\cite{projections2018,ghz}. A general multipartite state has no such decomposition. Other self-tests exploit the stabilizers of graph states~\cite{mcgraph,baccari} or the distribution of excitations in $W$ and Dicke states~\cite{wstate,projections2018}. Dedicated tests are also known for the totally antisymmetric state of $d$ particles with $d$ levels each~\cite{sahasuper,konderak}. Moving beyond such families also brings a fundamental ambiguity into play. Simultaneously conjugating the state and all measurements leaves every Bell probability unchanged~\cite{mckaguemosca}. A bipartite pure state is always locally unitarily equivalent to its conjugate. Already for three qubits the two can be inequivalent~\cite{vicente}. We allow the two alternatives to remain coherent. The corresponding notion of complex self-testing has also been studied for bipartite strategies~\cite{beyondreal}.

Quantum networks offer a route to universality. \v{S}upi\'c and colleagues used auxiliary entangled pairs shared with additional observers to provide local measurement references for an arbitrary pure entangled state~\cite{networks}. Networks also allow the indirect certification of mixed states~\cite{network2026}. Can the original observers obtain the references they need from the very state they wish to certify? Balanz\'o-Juand\'o and colleagues answered this question for all pure entangled states of qubits, with one target qubit per party~\cite{qubits}. Measurements at some sites can localize entanglement between two others~\cite{popp,zwerger}. By self-testing a suitable collection of the resulting pairs, the observers can identify the multipartite state~\cite{projections2018,qubits}.

Allowing arbitrarily many qubits still leaves a restriction on who holds them. A four-level system can be represented as two qubits, but a single laboratory can act jointly on both. Assigning them to two separated observers would impose a constraint absent from the original experiment. As Balanz\'o-Juand\'o and colleagues pointed out~\cite{qubits}, extending their approach to qudits calls for a sufficiently rich set of certified measurements on pairs with arbitrary Schmidt coefficients. Existing constructions include tensor products of Pauli measurements on maximally entangled systems of local dimension $2^m$~\cite{bowles} and arbitrary real projective measurements~\cite{realpvm}.

Even complete information about each pair leaves a question of compatibility. As \v{S}upi\'c and colleagues observed~\cite{projections2018}, a single local isometry must work for all the conditional tests. Alice's extraction cannot depend on a distant outcome unknown to her. If Alice holds a qubit, any pure entangled pair involving her occupies both local levels. If she holds a qutrit, her correlations with Bob may probe only levels $0$ and $1$, and those with Charlie only levels $0$ and $2$. Together the tests cover all three levels, yet neither probes interference between levels $1$ and $2$. What fixes the response of Alice's device to a superposition of those two levels?

Here we show that every pure entangled state of finitely many parties in arbitrary finite local dimensions can be self-tested with the original division into laboratories. In the qutrit example, Charlie's outcome selects the pair shared by Alice and Bob, and Bob's outcome selects the pair shared by Alice and Charlie. Both outcomes can occur in the same trial. This joint event links the two descriptions of level $0$. Using the same measurement settings at Alice in both tests then fixes the response to superpositions of levels $1$ and $2$. In general, we show how to certify tomographically complete sets of measurements on pairs with arbitrary Schmidt coefficients and how to choose conditional tests that together cover each local support. The same local isometries certify the state and any prescribed finite family of projective measurements on these supports, including measurements with complex matrix elements. The choice of complex conjugation is shared within each entangled factor.

\section{Universal self-testing in a standard Bell experiment}\label{sec:main}

In each trial, party $a$ receives an input $x_a$ and returns an outcome $o_a$. We specify a finite list of settings at each site and use all combinations of inputs. The parties share a state $\rho$ on $\bigotimes_a\K_a$ and perform local positive operator-valued measures (POVMs) with effects $M^a_{o|x}$. We place no bound on the finite dimensions of the spaces $\K_a$ and make no independence assumption on the source. Write $K_a=\supp\rho_a$ for the occupied local support.

For a pure target $\ket\psi$, let $H_a$ be the support of its reduced state at site $a$. A \emph{frame} on $H_a$ is a finite collection of orthonormal bases whose projectors span the Hermitian operators over the reals. Fix a basis on each $H_a$ and write $v^+=v$, $v^-=\bar v$, with the same convention for operators and subspaces. A two-dimensional flag records whether a projection acts as $P$ or as $\bar P$. On the target, flag and auxiliary registers, in that order, write
\[
 P^{\flag}=\sum_{f=\pm}P^f\otimes\pr f\otimes\id .
\]
A pure state is genuinely entangled if it is entangled across every bipartition. In general, factor $\psi$ over disjoint sets of sites into single-site states and genuinely entangled states $\psi_C$. Let $\mathcal C$ index the entangled factors. The parties in each $C$ share a common flag, which can remain coherent.

\begin{theorem}[Universal self-testing]\label{thm:full}
Let $\psi$ be a pure state of finitely many parties with arbitrary finite local dimensions. At each site prescribe any finite list of projective measurements on $H_a$, possibly empty. There is a finite extension of these lists by projective measurements, including a frame at each site with $\dim H_a\ge2$, with the following property.

Suppose a realization reproduces the full Bell table of the extended lists,
\begin{equation}
 \tr\!\left[\rho\bigotimes_a M^a_{o_a|x_a}\right]
   =\bra{\psi}\bigotimes_a P^a_{o_a|x_a}\ket{\psi}
 \quad \text{for all }\mathbf{x},\mathbf{o},
 \label{eq:bell}
\end{equation}
where $P^a_{o|x}$ are the target projections. Then there are local isometries $\Phi_a$ on $K_a$, with output $H_a\otimes\C^2\otimes\K'_a$ at each site in an entangled factor. Here $\K'_a$ is an auxiliary space. For every purification $\ket\Psi$ of $\rho$ with reference $E$, up to register order and suppressing single-site factors,
\begin{equation}
 \left(\bigotimes_a\Phi_a\otimes\id_E\right)\ket{\Psi}
  =\sum_{\mathbf f\in\{\pm\}^{\mathcal C}}
       \bigotimes_{C\in\mathcal C}
           \left(\ket{\psi_C^{f_C}}\ket{f_C}^{\otimes |C|}\right)
             \otimes\ket{\xi_{\mathbf f}},
 \qquad \sum_{\mathbf f}\|\xi_{\mathbf f}\|^2=1 .
 \label{eq:pure}
\end{equation}
The residual vectors can correlate the different factors and include $E$. For every prescribed outcome and every outcome of the chosen frame on $H_a$, with physical effect $M$ and target projection $P$, the same isometries satisfy
\begin{equation}
 M K_a\subseteq K_a,\qquad
 \Phi_a M v=P^{\flag}\Phi_a v \qquad(v\in K_a).
 \label{eq:pvm}
\end{equation}
At a single-site factor the isometry appends its target state. There is no flag, and each target projection acts as the scalar $0$ or $1$.
\end{theorem}

For a genuinely entangled $n$-party target, Eq.~\eqref{eq:pure} takes the simpler form
\begin{equation}
 \left(\bigotimes_a\Phi_a\otimes\id_E\right)\ket\Psi
 =\ket\psi\ket{+}^{\otimes n}\ket{\xi_+}
  +\ket{\bar\psi}\ket{-}^{\otimes n}\ket{\xi_-}.
 \label{eq:flags}
\end{equation}
The two orthogonal flag states distinguish the target and its complex conjugate. The correlations do not determine the coherence between these alternatives~\cite{mckaguemosca,networks}. Tracing out the flags may therefore leave a mixture. Equation~\eqref{eq:pvm} fixes the prescribed effects in the very same local coordinates as the state. The support restriction matters even for a maximally entangled pair, as the example in Appendix~\ref{sec:setup} illustrates.

\subsection{Proof strategy}

The requirement that one $\Phi_a$ work for the entire experiment is central to the proof. We proceed by induction on the number of parties. Conditioning on an outcome at one site can leave a pure entangled state among fewer parties~\cite{projections2018,qubits}. The smaller self-test identifies both this state and, at each remaining site, a set of bases whose projectors span the Hermitian operators on its reduced support. The projectors of this frame are themselves certified by the correlations. Their role is to let one party infer how another party's device acts on a chosen direction.

Each conditional test can give Alice a different isometry, perhaps even for a different subspace. To compare two tests, we condition on outcomes at \emph{different} sites. Both outcomes can then occur in the same trial. This joint event relates the physical systems the two tests identify at Alice. Using the same local inputs in both tests lets us compare their descriptions of superpositions.

We show how these comparisons give Alice a single isometry identifying a frame on her whole local space. We then prove that suitable comparisons exist for every pure entangled target, starting with arbitrary Schmidt spectra for two parties. Once each site has its frame, the unconditional correlations fix the joint state and enforce agreement of the conjugation flags within each entangled factor.

The construction uses the same input label whenever two tests compare a measurement. Other internal settings receive distinct labels. Measurements on a proper subspace have a separate outcome for its orthogonal complement. The full table therefore includes entries that combine a setting from one test with settings from another. All settings are fixed in advance. Appendix~\ref{sec:inputs} gives the complete list in recursive form.

\section{Conditional self-testing beyond qubits}\label{sec:qutrit}

A pure entangled pair of qubits has full local rank. A pair of qutrits can occupy only a plane at each site, even if the original state has full local rank. Consider the totally antisymmetric state~\cite{sahasuper,konderak}
\begin{equation}
 \ket{\calpha_3}=\frac1{\sqrt6}\sum_{i,j,k=0}^2\varepsilon_{ijk}\ket{ijk},
 \label{eq:alt}
\end{equation}
where $\varepsilon_{ijk}$ is the alternating tensor. Alice's reduced state is $\id/3$. Yet projecting Charlie onto any ray leaves Alice and Bob with a nonzero skew-symmetric coefficient matrix of order three. Its rank is always two. No choice of basis at Charlie exposes all three levels in a single pair. To see the ambiguity that remains even after testing many such pairs, compare $\calpha_3$ with the state $\mathcal S_3$ obtained by replacing $\varepsilon_{ijk}$ by $|\varepsilon_{ijk}|$.

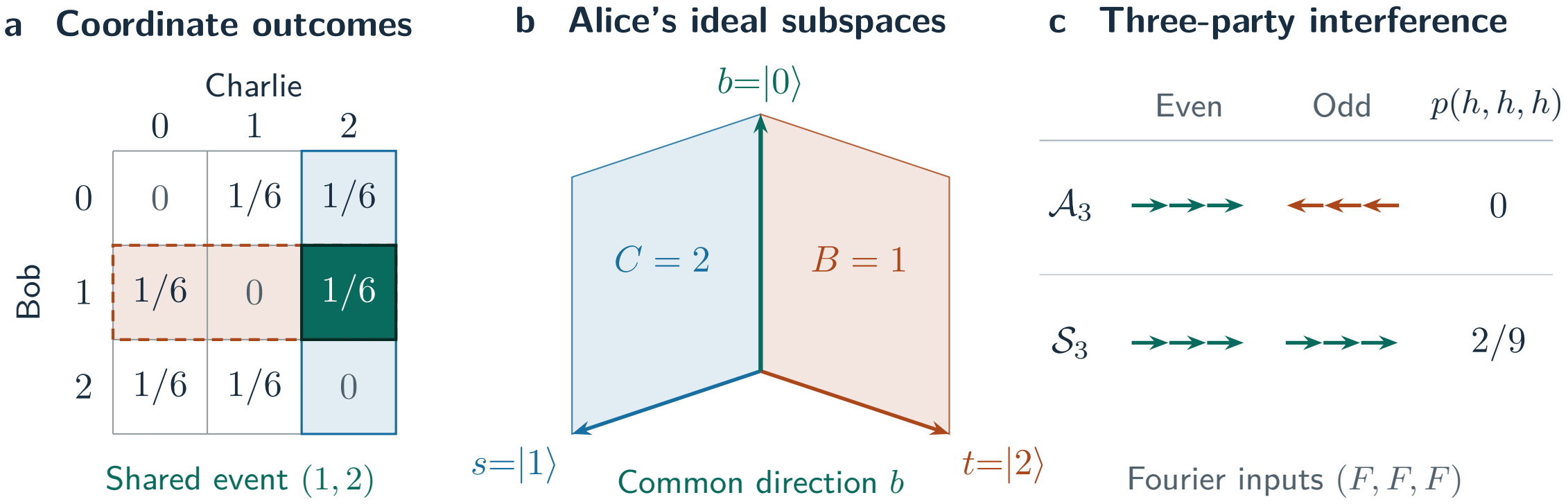
\begin{figure}[!htb]
\centering
\begin{tikzpicture}[x=1cm,y=1cm,>=Stealth,
  every node/.style={font=\sffamily\small,text=ink},
  panel/.style={anchor=west,font=\sffamily\bfseries\small},
  labelx/.style={font=\sffamily\footnotesize},
  ray/.style={line width=1pt,-{Stealth[length=1.8mm]}}]
\node[panel] at (0,4.6) {a\hspace{5pt} Coordinate outcomes};
\node[labelx] at (2.52,4.01) {Charlie};
\node[labelx,rotate=90] at (.37,2.03) {Bob};
\fill[blue!13] (2.98,.68) rectangle (3.88,3.38);
\fill[rust!14] (1.18,1.58) rectangle (3.88,2.48);
\fill[pine] (2.98,1.58) rectangle (3.88,2.48);
\foreach \j in {0,1,2}{
 \node at (1.63+.9*\j,3.62) {$\j$};
 \node at (.90,2.93-.9*\j) {$\j$};
 \node[text=grey] at (1.63+.9*\j,2.93-.9*\j) {$0$};
}
\foreach \i/\j in {0/1,0/2,1/0,2/0,2/1}
  \node at (1.63+.9*\j,2.93-.9*\i) {$1/6$};
\node[text=white] at (3.43,2.03) {$1/6$};
\foreach \k in {0,1,2,3}{
 \draw[grey!62,thin] (1.18+.9*\k,.68) -- ++(0,2.70);
 \draw[grey!62,thin] (1.18,.68+.9*\k) -- ++(2.70,0);
}
\draw[blue,semithick] (2.98,.68) rectangle (3.88,3.38);
\draw[rust,thick,densely dashed] (1.18,1.58) rectangle (3.88,2.48);
\draw[pine!40!black,thick] (2.98,1.58) rectangle (3.88,2.48);

\node[text=pine,labelx] at (2.40,.23) {Shared event $(1,2)$};
\node[panel] at (4.88,4.6) {b\hspace{5pt} Alice's ideal subspaces};
\coordinate (o) at (7.36,1.28);
\coordinate (s) at (5.56,.68);
\coordinate (t) at (9.16,.68);
\coordinate (b) at (7.36,3.73);
\filldraw[draw=blue!85,fill=blue!13] (o)--(s)--($(s)+(b)-(o)$)--(b)--cycle;
\filldraw[draw=rust!85,fill=rust!14] (o)--(t)--($(t)+(b)-(o)$)--(b)--cycle;
\draw[ray,blue] (o)--(s) node[below left=-1pt,text=blue] {$s{=}\ket{1}$};
\draw[ray,rust] (o)--(t) node[below right=-1pt,text=rust] {$t{=}\ket{2}$};
\draw[ray,pine,very thick] (o)--(b) node[above=-1pt,text=pine] {$b{=}\ket{0}$};
\node[text=blue] at (6.42,2.35) {$C=2$};
\node[text=rust] at (8.30,2.35) {$B=1$};
\node[text=pine,labelx] at (7.36,.23) {Common direction $b$};
\node[panel] at (9.97,4.6) {c\hspace{5pt} Three-party interference};
\node[labelx,text=grey] at (11.45,3.82) {Even};
\node[labelx,text=grey] at (12.91,3.82) {Odd};
\node[labelx] at (14.39,3.82) {$p(h,h,h)$};
\foreach \y/\state/\prob in {2.86/\calpha_3/0,1.55/\mathcal S_3/{2/9}}{
 \node at (10.32,\y) {$\state$};
 \node at (14.4,\y) {$\prob$};
 \foreach \a in {0,1,2}{
  \draw[ray,pine] (10.90+.36*\a,\y)--++(.35,0);
  \ifdim\y pt>2pt
   \draw[ray,rust] (13.45-.36*\a,\y)--++(-.35,0);
  \else
   \draw[ray,pine] (12.37+.36*\a,\y)--++(.35,0);
  \fi
 }
}
\draw[grey!48] (10.02,3.48)--(14.92,3.48);
\draw[grey!28] (10.02,2.20)--(14.92,2.20);
\node[text=grey,labelx] at (12.46,.23) {Fourier inputs $(F,F,F)$};
\end{tikzpicture}
\caption{\textbf{Overlapping conditional subspaces of a three-qutrit state.}
\textbf{a}, Joint probabilities for Bob and Charlie measuring $Z$ on either $\calpha_3$ or $\mathcal S_3$. The column $C=2$ (solid) and the row $B=1$ (dashed) intersect at an event of probability $1/6$.
\textbf{b}, For $\calpha_3$, fixing only $C=2$ leaves Bob free to vary his input. Fixing only $B=1$ leaves Charlie free. The two ideal planes at Alice share the direction $b$.
\textbf{c}, For the specified Fourier inputs each arrow contributes $1/\sqrt{162}$ in magnitude to the amplitude for $hhh$. Even and odd permutations interfere destructively for $\calpha_3$ and constructively for $\mathcal S_3$. The coincidence alone does not certify the measurements.}
\label{fig:views}
\end{figure}

In the coordinate basis $Z$ both states give the six permutations of $0,1,2$ with equal probability. Conditional on Charlie obtaining 2, the two pairs are $(\ket{01}-\ket{10})/\sqrt2$ and $(\ket{01}+\ket{10})/\sqrt2$. A local sign change interchanges them while preserving $Z$. The same holds for each choice of conditioning party and outcome. If the nine tests use separate input labels apart from $Z$, the devices can incorporate the sign changes into the corresponding measurements. Thus $\mathcal S_3$ can pass all nine separate tests for $\calpha_3$.

The states themselves are inequivalent. Projecting Charlie onto $h=(\ket0+\ket1+\ket2)/\sqrt3$ in $\mathcal S_3$ gives a matrix with zero diagonal and equal nonzero off-diagonal entries, of rank three. The maximum attainable rank is invariant under local unitaries. Both states are real with equal local ranks, so extraction could leave only a product residual state and would require such unitaries.

For the specified Fourier basis $F$ containing $h$, the coincidence $hhh$ distinguishes the two states (Fig.~\ref{fig:views}c). But devices sharing $\calpha_3$ could also produce zero coincidences and uniform marginals by repeating $Z$ on input $F$ and reporting $h$ whenever they obtain 0. The highlighted event in Fig.~\ref{fig:views}a exposes this substitution. It selects level 0 at Alice, so $p(h,1,2\mid F,Z,Z)$ is $1/18$ for the Fourier measurement and $1/6$ for the relabelled $Z$. We now use this same event to compare two conditional self-tests.

\subsection{A common physical subspace}

Read Fig.~\ref{fig:views}a first by columns. On trials in which Charlie measures $Z$ and obtains 2, Alice and Bob can test a pair on levels 0 and 1. Bob is free to vary his input. Another column would expose level 2, but no trial belongs to both columns. Reading by rows gives a different possibility. If Bob measures $Z$ and obtains 1, Alice and Charlie can test a pair on levels 0 and 2. Now Charlie is free to vary his input. The two samples have the event $(B,C)=(1,2)$ in common.

Call the column test $p$ and the row test $q$. At Alice the two ideal planes meet along $b=\ket0$ (Fig.~\ref{fig:views}b). In a device of arbitrary dimension even a single ideal level can be represented by a large subspace. Denote by $D_p(b)$ the space of all physical representatives of $b$ in the column test, allowing every occupied auxiliary vector and both signs. Define $D_q(b)$ similarly. The separate self-tests give no identification between these spaces.

Suppose each pair test has certified the state, the coordinate measurement and a frame at each end. We give the two-party construction below. Within the column, Bob's outcome 1 acts as $\pr1$ on the extracted qubit and as the identity on the auxiliary system. Thus it selects level 0 at Alice while retaining her entire auxiliary marginal. In column coordinates her unnormalized state for the joint event is
\begin{equation}
 \widetilde\rho_A^{(1,2)}
 =\frac16\bigoplus_{f=\pm}\pr0\otimes\sigma_{p,f},
 \qquad \sum_f\tr\sigma_{p,f}=1 .
 \label{eq:survival}
\end{equation}
Here $\sigma_{p,f}$ includes the weight of flag $f$ in the normalized column. The factor $1/6$ comes from the column probability $1/3$ and Bob's conditional probability $1/2$. The identity action on the auxiliary system is essential. A probability of $1/2$ alone would also allow Bob to select half the auxiliary weight.

Read the event again from the row. Charlie's outcome 2 now selects level 0 at Alice and leaves the row's auxiliary marginal intact. Both calculations describe the same physical state at Alice. Taking its support in the original device gives
\begin{equation}
 D_p(b)=\supp\widetilde\rho_A^{(1,2)}=D_q(b).
 \label{eq:located}
\end{equation}
The equality holds before we distinguish the two signs. The column and the row could still split this common space differently into the two conjugation sectors.

\subsection{Interference between the two planes}

Let $s=\ket1$ and $t=\ket2$. Neither pair contains both $s$ and $t$. To compare their phases relative to $b$, Alice uses the same Fourier input in the two tests,
\begin{equation}
 u_k=(\omega^{-k}s+b+\omega^k t)/\sqrt3,\qquad
 \omega=\exp(2\pi\ii/3),\qquad k=0,1,2 .
 \label{eq:fourier}
\end{equation}
Conjugation fixes $u_0=h$ and exchanges $u_1$ and $u_2$. The coincidence in Fig.~\ref{fig:views}c is insensitive to this exchange. The correlations of the other two outcomes with Bob and Charlie resolve the relative choice of conjugation.

To see what the correlations imply, consider the column pair $(\ket{01}-\ket{10})/\sqrt2$. A projection at Bob onto $r_k=(\ket0+\omega^{-k}\ket1)/\sqrt2$ would leave Alice along $s-\omega^k b$. This direction is orthogonal to $u_k$, so outcome $k$ would be impossible. Bob need not even have an input with outcome $r_k$. His certified frame gives real coefficients $c_{o,x}$ such that $\pr{r_k}=\sum_{o,x}c_{o,x}P^B_{o|x}$ on the pair. The relevant zero is an identity among observed probabilities,
\[
       \sum_{o,x} c_{o,x}\,p(k,o,2\mid F,x,Z)=0 .
\]
The coefficients may have either sign. Their combination on Bob's occupied support in the column is a projection that leaves the auxiliary system untouched. Positivity therefore forces Alice's physical projection $Q_k$ to annihilate every representative of $s-\omega^k b$ in the positive sector and of its conjugate in the negative sector. We use a single local Naimark dilation for all inputs (Appendix~\ref{sec:setup}). Charlie's frame gives the analogous constraint in the row.

Consider a positive sector in the column and a negative sector in the row. For fixed but arbitrary auxiliary vectors, write $v_x$ for the column representative of $x$ and $w_x$ for the row representative of $\bar x$. In the ideal planes the two amplitude ratios relative to $b$ are $\omega^k$ and $\omega^{-k}$. Conjugating the second makes them equal. The two zero constraints therefore give
\[
 Q_kv_s=\omega^k Q_kv_b,\qquad Q_kw_t=\omega^k Q_kw_b .
\]
The coordinate measurement distinguishes $v_s$ from $w_t$ with certainty. Indeed, the same physical input $Z$ assigns them outcomes 1 and 2 in their respective tests. Hence they are orthogonal. Resolving their inner product with the \emph{same} Fourier projections gives
\begin{equation}
 0=\ip{w_t}{v_s}
 =\sum_k\ip{Q_kw_t}{Q_kv_s}
 =\sum_k\ip{Q_kw_b}{Q_kv_b}
 =\ip{w_b}{v_b}.
 \label{eq:interference}
\end{equation}
The phases cancel term by term. Consequently the positive copy of $b$ in the column is orthogonal to the negative copy in the row. Reversing the signs excludes the other mismatch. By Eq.~\eqref{eq:located} the two descriptions of level 0 agree separately for each sign.

We can now predict interference between levels 1 and 2. Assume first that the positive sector is occupied and take a common unit vector $v_b=w_b$ in it. Use its auxiliary coordinate in each plane to define $v_s$ and $w_t$. This time the two phase ratios are $\omega^k$ and $\omega^{-k}$. Orthogonality of $v_s$ and $v_b$ implies $\sum_k\omega^k\|Q_kv_b\|^2=0$. The weights sum to one, so all three equal $1/3$. For $k=0$ the two projected vectors both equal $Q_0v_b$. Thus
\begin{equation}
 \left\|Q_0\frac{v_s+w_t}{\sqrt2}\right\|^2=\frac23,\qquad
 \left\|Q_0\frac{v_s-w_t}{\sqrt2}\right\|^2=0 .
 \label{eq:fringe}
\end{equation}
The probabilities are unchanged in the negative sector. Alice's correlations with two different partners have fixed the response to superpositions that neither conditional pair could prepare on its own.

Two simplifications were special to this example. Both partners could select exactly the same line, and the two planes already spanned the whole target. In general the comparison only needs to establish inclusion of the physical subspaces representing a common line. Several subspaces may also be needed to span a site. We next show why a one-sided inclusion suffices, even when the subspaces admit many linear relations.

\section{Compatibility of conditional self-tests}\label{sec:compat}

Consider finitely many conditional tests at Alice. Work in a single projective dilation for all inputs, as in Appendix~\ref{sec:setup}. Test $p$ identifies the state of an entangled factor containing Alice and a frame at each remote site of that factor. Write $S_p\subseteq H_A$ and $K_p\subseteq K_A$ for her ideal and physical supports. Inverting the extraction on its image gives isometries $W_p^f:S_p^f\otimes\LL_{p,f}\to K_p$ whose ranges decompose $K_p$ orthogonally (Appendix~\ref{sec:conditional}). The space $\LL_{p,f}$ is the occupied auxiliary space in sector $f$.

\subsection{What the correlations determine on a subspace}

A rank-one outcome $P_u$ of a measurement on $H_A$ can have a nonprojective compression to $S_p$. Nevertheless, the remote frame in test $p$ lets us probe every $v\in S_p$. In Schmidt bases across Alice's cut, write the normalized conditional state as $\sum_j t_j\ket j\ket{a_j}$ with $t_j>0$. For $v=\sum_j v_j\ket j$, contracting against $\ket{r_v}=\sum_j(\bar v_j/t_j)\ket{a_j}$ gives $v$. Expanding $\pr{r_v}$ in products of remote frame projections thus determines the response of Alice's device to this direction from separate Bell entries.

In particular, if $v\perp u$, the response vanishes. Positivity forces the physical projection $Q_u$ to annihilate \emph{every} representative of $v$ in $K_p$. Linearity then gives
\begin{equation}
 Q_u W_p^f(v^f\otimes z)=\ip{u^f}{v^f}\, A_{u,p,f}z ,
 \qquad v\in S_p,\quad z\in\LL_{p,f}.
 \label{eq:amplitude}
\end{equation}
The map $A_{u,p,f}$ may have range outside $K_p$. This freedom is essential when the same measurement probes several subspaces. Appendix~\ref{sec:conditional} proves Eq.~\eqref{eq:amplitude} including the case of coherent flags.

For a unit vector $b\in S_p\cap S_q$, write $D_p^f(b)=W_p^f(b^f\otimes\LL_{p,f})$. Put $D_p(b)=\bigoplus_f D_p^f(b)$ as in Sec.~\ref{sec:qutrit}. A comparison directed from $p$ to $q$ will establish
\begin{equation}
 D_p^f(b)\subseteq D_q^f(b),\qquad f=\pm .
 \label{eq:link}
\end{equation}
We use the inclusion for both signs. It transports the auxiliary space of $p$ isometrically into that of $q$ by identifying the two representatives of $b$. We do not need a map in the reverse direction.

\begin{proposition}[Compatibility of conditional self-tests]\label{prop:compat}
Let the conditional descriptions above be given on a common device, with $\dim H_A\ge2$. Suppose there is a set of starting tests $\mathcal P$ such that
\begin{equation}
 \sum_{p\in\mathcal P} K_p=K_A,\qquad
 \sum_{q\in\mathcal R(p)} S_q=H_A
       \quad\text{for every }p\in\mathcal P ,
 \label{eq:two-spans}
\end{equation}
where $\mathcal R(p)$ consists of $p$ and the tests reachable from it by comparisons satisfying Eq.~\eqref{eq:link}. Choose the common frame of Appendix~\ref{sec:choice} on $H_A$ with all rays nonorthogonal to every selected comparison direction. Suppose its physical basis measurements are projective, with the same labels in all tests, and satisfy Eq.~\eqref{eq:amplitude} in each test. Then one isometry $\Phi_A$ identifies every outcome of this frame on $K_A$ in the sense of Eq.~\eqref{eq:pvm}.
\end{proposition}

The first sum covers the device as the starting test varies. The second covers the target while the starting test stays fixed. To see why both are needed, we describe the construction here and give the proof in Appendix~\ref{sec:extraction}.

\subsection{Extension to the whole target space}

Fix an auxiliary vector in the positive sector of a starting test and carry it along a chosen sequence of comparisons to each subspace. Agreement on the shared lines must extend to all linear relations among the subspaces.

Choose a frame on $H_A$ with every ray $u$ nonorthogonal to every comparison direction $b$. A generic rotation suffices. For $x$ in either subspace of a comparison, $x-(\ip u x/\ip u b)b$ is perpendicular to $u$. As for the Fourier input in Sec.~\ref{sec:qutrit}, the physical projection $Q_u$ annihilates its representative. Hence
\begin{equation}
 Q_u v_x=\ip u x\,a_u,\qquad a_u=\frac{Q_u v_b}{\ip u b}.
 \label{eq:extendray}
\end{equation}
The two subspaces give the same $a_u$ because they share $v_b$. The action of $Q_u$ on either subspace fixes this vector uniquely. It therefore remains the same at the next comparison, even if $b$ changes. Summing over one frame basis $\BB$ gives
\[
                  v_x=\sum_{u\in\BB}\ip u x\,a_u .
\]
This single linear formula extends to all of $H_A$. Every decomposition of $x$ into vectors from the subspaces gives the same physical vector. The negative sector uses conjugate coefficients.

The same formula works for every basis of the common frame. In fact, for each fixed start and sign it gives a single map
\begin{equation}
 V_f(x\otimes z)=\sum_{u\in\BB}\ip{u^f}{x}\,A_{\BB,u,f}z ,
 \label{eq:extend}
\end{equation}
where $A_{\BB,u,f}$ is the coefficient map transported from the starting test. The basis label matters because the same ideal ray may occur in different measurements. The maps obtained with different bases agree on every transported subspace, hence on their span. Projectivity within each basis now implies $Q_{\BB,u}V_f=V_f(P_u^f\otimes\id)$.

\subsection{A single local isometry}

The images of the maps $V_f$ contain all starting sectors. They span $K_A$, but may overlap. Choosing a separate extraction on each image would leave its action on their intersections undetermined. Instead, Alice uses the same frame projections on the entire device. She coherently copies the coordinate $j$, exchanges it with $0$ in the old system and uses the imaginary direction of the frame to read the sign $f$. On every image, for $v_j=V_f(e_j^f\otimes z)$, the resulting isometry satisfies
\begin{equation}
                    T_A v_j=\ket{j,f}\otimes v_0 .
 \label{eq:reset}
\end{equation}
Resetting the coordinate prevents the discarded system from retaining a record of $j$. The explicit operator in Eq.~\eqref{eq:circuit} uses no remote outcome and is an isometry even outside the occupied support. This is why overlaps between the images cause no ambiguity.

\section{Self-testing arbitrary pure entangled states}\label{sec:construction}

We now construct the comparisons required by Proposition~\ref{prop:compat}. In the two-party case the Schmidt decomposition supplies the shared directions. With more parties we obtain them by conditioning on two different partners, as in Fig.~\ref{fig:views}.

\subsection{Bipartite states and local measurements}

The induction requires more than a self-test of the bipartite state. For any Schmidt spectrum, the same correlations must also certify local measurements spanning all Hermitian operators on each support, including the imaginary directions needed to compare phases.

For $\sum_j a_j\ket{j,j}$ with $a_j>0$, test adjacent pairs of Schmidt levels~\cite{cgs}. An active outcome occurs exactly when the other party's Schmidt label belongs to the pair. All its settings thus probe the same component of weight $a_j^2+a_{j+1}^2$. Neighbouring pairs share the entire physical support of their common coordinate.

Two tilted CHSH tests~\cite{bamps} each certify a flip between the two levels, but leave their relative angle undetermined. For example, with an auxiliary Bell pair both sites could use $X\otimes\id$ and $X\otimes Z$. These flips commute, yet attain both tilted maxima. A further setting along the bisector, together with a vanishing cross correlation, forces anticommutation on the occupied block (Appendix~\ref{sec:bisector}). This gives the three Pauli directions with the same conjugation sign at both ends~\cite{woodhead,bowles}.

For $d\ge3$, one Fourier basis of the $d$ Schmidt coordinates at each site compares all consecutive pairs. The amplitude ratios of the two neighbours relative to coordinate $j$ are conjugates. The cancellation in Eq.~\eqref{eq:interference} therefore works with all $d$ outcomes. The sign decompositions of the shared coordinate agree, so every comparison is onto. Starting from any pair we can therefore reach the whole chain. The physical supports of all pairs together exhaust the occupied space. In dimension two a single pair suffices. This gives a frame at each end (Appendix~\ref{sec:pair}). The recovery of the state from these frames, given below, completes the base case.

\subsection{Conditional subspaces of multipartite states}

Assume the joint state and measurement result for smaller genuinely entangled factors. Fix Alice in a genuinely entangled state of at least three parties. We need to find enough conditional tests to see every level at Alice, while keeping a common event for each comparison.

The problem is visible in Fig.~\ref{fig:views}a. Starting from the column $C=2$, we cannot use the row $B=2$ for a direct comparison because the two outcomes never coincide. Yet the remaining rows expose the $12$ and $02$ planes, which already span Alice's qutrit. For an arbitrary state, the following choice of Charlie's basis ensures that the rows meeting each column still suffice.

Choose two other parties, Bob and Charlie. For a Charlie outcome $y$ let $\ket{\psi_y}=\bra y_C\ket\psi$ and view the remaining amplitudes as a linear map on Bob's bras,
\[
                     M_y\bra x=\bra x_B\ket{\psi_y}.
\]
Choose a basis such that every $\psi_y$ is genuinely entangled and each $M_y$ has the largest rank $r$ attainable by varying Charlie's bra. The first condition lets us apply the induction hypothesis. The second will allow us to discard rows that miss the column. Maximal rank here need not mean full rank.

To see why almost every basis works, consider the localization of entanglement~\cite{zwerger}. Across each cut of the remaining parties, some contraction must have rank at least two. Otherwise the contractions, which form a linear space, would all have a common factor on one side of that cut. Restoring Charlie would leave the original state separable across a cut. A nonvanishing minor of order two for each cut and a maximal minor of order $r$ at Bob thus give finitely many polynomial conditions. Almost every basis avoids their zeros simultaneously (Appendix~\ref{sec:induction}).

\subsection{Coverage of the target and the device}

Fix $y$. Use the test of $\psi_y$ as the starting test $p$. Take an orthonormal basis $x_1,\ldots,x_r$ of Bob's support in $\psi_y$. Give Bob a measurement resolving these vectors, with a separate outcome for the complement. Each $x_i$ defines a second test by conditioning on Bob \emph{alone}. Its target and the joint contraction are
\begin{equation}
 \ket{\chi_i}=\bra{x_i}_B\ket\psi,\qquad
 \ket{\varphi_i}=\bra y_C\ket{\chi_i}=M_y\bra{x_i}\ne0 .
 \label{eq:childmain}
\end{equation}
Bob's input for each possible $y$ is on the list before the experiment. He never has to learn Charlie's outcome.

\noindent\textbf{The target at fixed $y$.}
Bob's complementary outcome can have positive probability when Charlie's result is ignored. Why can it reveal no new direction at Alice? Take a bra $\ell$ in $\ker M_y$. If $M_z\ell$ were outside $\ran M_y$ for some Charlie bra $\bra z$, then $M_y+\epsilon M_z$ would have an additional independent column $\epsilon M_z\ell$ for sufficiently small nonzero $\epsilon$. This contradicts maximality. Consequently
\begin{equation}
 M_z\ker M_y\subseteq\ran M_y\qquad\text{for every }\bra z .
 \label{eq:max}
\end{equation}
Every Bob bra is a combination of the $\bra{x_i}$ plus a kernel vector. The latter's contribution lies in the span of the $M_y\bra{x_i}$. Thus $M_z\bra{x_i}$, as $z$ and $i$ vary, span all double contractions. Contracting the remaining sites except Alice gives
\begin{equation}
 H_A=\sum_i S_A(\chi_i),
 \label{eq:idealspan}
\end{equation}
where $S_A$ denotes the reduced support at Alice. Maximal rank thus ensures that the rows meeting the chosen column already span Alice's entire local space. Even when Bob's complementary outcome occurs, it cannot enlarge this span. The extra contractions used in the argument require no additional settings.

Keep the tests $q$ for which $S_A(\chi_i)$ extends beyond $S_A(\psi_y)$. Each also contains the nonzero common subspace $S_A(\varphi_i)$, so its dimension is at least two. Even if $\chi_i$ factorizes, the induction hypothesis applies to its entangled factor containing Alice.

\noindent\textbf{The comparison between tests.}
Fix a unit vector $b\in S_A(\varphi_i)$. In $p$, Bob's outcome $x_i$ acts as a projection on his conditional support. Write $\rho_A(\eta)=\tr_{\ne A}\pr{\eta}$ for the marginal of a possibly unnormalized vector. Let $X_i$ and $Y_y$ denote the physical outcome projections at Bob and Charlie. The joint event retains the whole auxiliary support for each direction in $S_A(\varphi_i)$. In particular,
\begin{equation}
 D_p(b)\subseteq\supp\rho_A(X_iY_y\Psi)
       \subseteq\supp\rho_A(X_i\Psi)=K_q .
 \label{eq:transport}
\end{equation}
The first inclusion follows from Eq.~\eqref{eq:survive}. For the second we sum over Charlie's outcomes, keeping Bob's input fixed. In the child, Charlie's outcome need not compress to a projection. We therefore use only the forward inclusion.

To locate these vectors within $K_q$, we pair Alice's frame inputs from $q$ with the remote inputs from $p$. The resulting probe of $b$ gives zero weight on every direction in $S_q$ orthogonal to $b$. Positivity on $K_q$ then gives $D_p(b)\subseteq D_q(b)$. It remains to match the signs. If the two subspaces are orthogonal away from $b$, we use the Fourier input of Eq.~\eqref{eq:fourier}. Otherwise the certified frames suffice (Appendix~\ref{sec:line}). Either comparison gives $D_p^f(b)\subseteq D_q^f(b)$ for each sign, as required by Eq.~\eqref{eq:link}.

\noindent\textbf{The device over all $y$.}
Summing over Charlie's complete measurement gives
\begin{equation}
 \rho_A(\Psi)=\sum_y\rho_A(Y_y\Psi).
 \label{eq:physcover}
\end{equation}
The supports of the positive summands span $K_A$. These are precisely the starting supports, one for each $y$. We have spanned the target at each fixed $y$ and the device by varying $y$. Proposition~\ref{prop:compat} now supplies a single isometry at Alice. We repeat the construction at every site.

\subsection{Recovery of the multipartite state}

We have identified a frame at each site. Within Alice's laboratory the same extraction works for all conditional tests, but her convention for imaginary amplitudes could still differ from Bob's. The unconditional correlations settle this question and identify the state in the same step.

Consider a genuinely entangled factor and write $P_\psi=\pr\psi$ for its target projector. Following the partial-transpose argument of \v{S}upi\'c and colleagues~\cite{networks,broadcast}, we use the frames to expand this projector. Since their products span the Hermitian operators, there are real coefficients $c_{\mathbf o,\mathbf x}$ such that
\[
 P_\psi=\sum_{\mathbf o,\mathbf x} c_{\mathbf o,\mathbf x}
        \bigotimes_a P^a_{o_a|x_a}.
\]
Taking the same linear combination of joint probabilities gives $\tr(P_\psi^2)=1$. We can evaluate this expression in any realization because the local isometries have already identified every projection in the expansion. In a sector with negative flags at the sites in $J$, conjugation transposes each Hermitian projection at those sites. Thus the observed value satisfies
\begin{equation}
 1=\sum_J\tr(\tau_J P_\psi^{T_J}),\qquad
 \tau_J\ge0,\qquad\sum_J\tr\tau_J=1 ,
 \label{eq:score}
\end{equation}
where $\tau_J$ is the unnormalized state of the extracted target registers in that sector and $T_J$ is partial transposition.

For a nonempty proper subset $J$, let $\lambda_i$ be the Schmidt amplitudes across the cut $J|J^c$. In the Schmidt bases, conjugated on the transposed side, the partial transpose has eigenvalues $\lambda_i^2$ on the equal-index vectors. It exchanges the two vectors with indices $ij$ and $ji$ with amplitude $\lambda_i\lambda_j$, giving eigenvalues $\pm\lambda_i\lambda_j$ for $i<j$~\cite{vidal}. Its largest eigenvalue is therefore $\max_i\lambda_i^2<1$. For $\calpha_3$ it is $1/3$ across every cut. Thus even if every site separately had the correct reduced state, any weight on unequal signs would lower the value in Eq.~\eqref{eq:score}.

For the two uniform choices of sign the operators are the rank-one projectors onto $\psi$ and $\bar\psi$. To attain one, each occupied sector must be supported on the corresponding line. This identifies the state within each sector. It leaves their mutual coherence undetermined because the frame projections are diagonal in the flags. Keeping the purifying system gives exactly Eq.~\eqref{eq:flags}.

\subsection{Joint certification of the prescribed measurements}

The other sites' frames can now probe any direction in a local support. For a prescribed projection, its outcome has zero weight on its kernel and the complementary outcome has zero weight on its range. Positivity fixes both actions on every occupied auxiliary vector. This also rules out leakage from the occupied support and allows us to return to the original POVM effects. Indeed, if $J$ is the common Naimark embedding and $Q$ the dilated projection for an effect $M$, invariance gives $QJv=JJ^\dagger QJv=JMv$ for every occupied vector $v$. Composing the extraction with $J$ proves Eq.~\eqref{eq:pvm} for the original device (Appendix~\ref{sec:original}).

This last step explains the role of measurements in the induction. The state of a smaller system tells us which directions a remote outcome should select. Certifying the action of that outcome guarantees that it retains the auxiliary support needed to compare two conditional tests. We have now recovered both conclusions for the larger system.

Each recursive call involves fewer parties. For a product of genuinely entangled factors, apply the argument to each marginal with the remaining sites in the reference. The resulting constraints hold simultaneously on disjoint registers. The unconditional correlations thus fix the state extracted by the local maps, up to a common, possibly coherent choice of conjugation within each entangled factor. The same maps identify the prescribed measurements on the occupied local supports.

\clearpage
\section{Discussion}\label{sec:discussion}
The parties can establish local measurement references using the very state they wish to certify. In quantum networks these references can be supplied by auxiliary entangled pairs~\cite{networks}. The two conditional pairs in Fig.~\ref{fig:views} illustrate how the original parties can achieve this together. Neither pair can prepare a superposition of levels $1$ and $2$ at Alice. Yet their correlations with the same device fix its response to both superpositions in Eq.~\eqref{eq:fringe}. Reversing the relative sign changes the probability of the same Fourier outcome from $2/3$ to zero.

The same local isometry that extracts the state also fixes the relative geometry of the prescribed measurements. Suppose that two prescribed bases at one site are mutually unbiased. Within the occupied support, every normalized vector that gives a definite outcome in one basis gives a uniform distribution in the other. This holds even when the local marginal is far from maximally mixed. For arbitrary bases the probabilities are the squared overlaps of the corresponding basis vectors (Appendix~\ref{sec:original}). Bell inequalities have also been used to certify measurement overlaps~\cite{tavakoli2021mum,alves2022overlap}.

For maximally entangled pairs and several structured multipartite families, a few measurement settings per party suffice to certify the state~\cite{satwapSelfTest,projections2018,baccari}. When the measurements themselves are also of interest, how many settings must be added to a prescribed list? In our bipartite construction a single Fourier basis at each site compares all neighbouring pairs of Schmidt levels. Identifying which comparisons can share a setting in a multipartite experiment could substantially reduce the number of inputs.

Our proof uses exact probabilities. In general, an exact self-test of a correlation need not be robust~\cite{chenzhao}. With auxiliary Bell pairs, Liu and colleagues obtained polynomial sample complexity for robust self-testing of almost all multiqubit states~\cite{liu}. One difficulty in our construction is that a comparison may rely on a rare joint outcome. A small error in the full table can then become large after conditioning. Can one combine several such comparisons so that the error bound depends on the total probability of the selected outcomes, even when each of them is rare?

\section*{Statement of AI use}
We used ChatGPT (Astra 6.2) to help develop proof strategies, and prepare the manuscript. The authors take full responsibility for the results.

\clearpage
\appendix
\appendicestrue
\renewcommand{\thesubsection}{\thesection.\arabic{subsection}}
\makeatletter
\@addtoreset{equation}{section}
\makeatother
\renewcommand{\theequation}{\thesection\arabic{equation}}
\renewcommand{\theHsection}{app.\Alph{section}}
\renewcommand{\theHsubsection}{\theHsection.\arabic{subsection}}
\renewcommand{\theHequation}{\theHsection.\arabic{equation}}

\section{Mathematical preliminaries and experimental conventions}\label{sec:setup}

We prove Theorem~\ref{thm:full} by induction on the number of parties in a genuinely entangled factor. Appendices~\ref{sec:conditional}--\ref{sec:extraction} derive the local comparison and extraction used in both the base case (Appendix~\ref{sec:pair}) and the induction step (Appendix~\ref{sec:induction}). Appendix~\ref{sec:closure} completes both arguments by recovering the state and the prescribed effects from the certified frames.

Target and device spaces are finite-dimensional complex Hilbert spaces. All outcome sets are finite. For any vector $\eta$, possibly unnormalized, put $\rho_a(\eta)=\tr_{\ne a}\pr{\eta}$ and $S_a(\eta)=\supp\rho_a(\eta)$. Thus $H_a=S_a(\psi)$ for the normalized target $\psi$.

We use $f=\pm1$ for the two signs. Although $v\mapsto\bar v$ is antilinear, all physical operators and isometries in the proof are complex linear.
It suffices to prove the assertion for one purification. Any other purification differs by an isometry between the occupied reference supports, which commutes with the local maps and changes only the residual vectors. Enlarging the auxiliary space extends $\Phi_a$ to the whole device. The assertions concern only its occupied support.

The restriction on the prescribed measurements is essential. For example, embed one half of a maximally entangled qubit pair in three dimensions. The projection onto $(\ket0+\ket2)/\sqrt2$ and the effect $\pr0/2$ have the same compression to the occupied $01$ plane, hence the same single-round probabilities against any measurement on the other side. Acting on the state, however, they give vectors of squared norm $1/4$ and $1/8$, respectively. A projection that takes the target out of its support cannot in general be certified in the sense of Eq.~\eqref{eq:pvm}.

\subsection{One projective model for the whole table}

At a given site introduce a pointer with as many basis vectors as the largest number of outcomes of any setting. Fix an initial unit vector $\eta$ and the embedding $Jv=v\otimes\eta$. For each input $x$ with $m_x$ outcomes extend the isometry on $\ran J$ defined by
\[
     U_xJv=\sum_{o=1}^{m_x}\sqrt{M_{o|x}}\,v\otimes\ket{o}
\]
to a unitary. For that input partition the \emph{whole} pointer basis into $m_x$ groups. Group $o$ contains its vector $\ket{o}$ and the first group also receives the unused basis vectors. If $\Pi_{o|x}$ are the group projections, then
\begin{equation}
 Q_{o|x}=U_x^\dagger(\id\otimes\Pi_{o|x})U_x,\qquad
 \sum_oQ_{o|x}=\id,\qquad J^\dagger Q_{o|x}J=M_{o|x}.
 \label{eq:dilation}
\end{equation}
This preserves Eq.~\eqref{eq:bell} because each site uses a single input. The same embedding works for all inputs, and a repeated label denotes the same physical projection. Two distinct settings with identical ideal outcomes need not have equal physical effects.

Until we return to the original devices, write $\Psi$ and $K_a$ for the embedded purification and its local supports. For a local operator $L$ and any pure vector $\eta'$,
\begin{equation}
 L\eta'=0\quad\Longleftrightarrow\quad
 L|_{S_a(\eta')}=0 .
 \label{eq:supp}
\end{equation}
This follows by taking a Schmidt decomposition at $a$. In particular, equality of two local actions on a pure vector gives equality on its entire local support, including the components of the output outside that support.

\subsection{Conditioning and nested measurements}

For an event of positive probability at other sites, apply the corresponding commuting projections to $\Psi$ and normalize. Keep those sites in the purification. Summing unused outcomes in Eq.~\eqref{eq:bell} and dividing by the event probability gives the conditional table. Reused inputs retain their physical meaning. The projected vector purifies the conditional state, irrespective of the instrument's state update.

In the construction, a measurement on a smaller ideal space $S\subset H$ is extended by the projection $\id_H-\Pi_S$ if this is nonzero. Inside that smaller test the extra outcome has zero probability, so its physical projection annihilates the occupied local support by Eq.~\eqref{eq:supp}. One may temporarily group it with one original outcome to invoke the smaller theorem with the original number of outcomes. Undoing the grouping leaves the same action on that support. Any further restriction at remote sites preserves this zero. Outside this test we keep the separate labels. A complementary outcome of weight zero here can have positive unconditional weight. The unused pointer components in Eq.~\eqref{eq:dilation} cannot.

We apply induction to projective measurements on the dilated devices throughout, without compressing them to a conditional support. We return to the original devices at the end.
\section{Measurement effects on a conditional support}\label{sec:conditional}

Consider a conditional test $p$ of an entangled factor containing Alice. We use a form of post-hoc measurement certification~\cite{realpvm,qubits} that also treats compressions to a proper subspace. Assume the state and the remote frames of this factor have already been certified. In the induction this is the theorem on fewer sites. For the first two-site step we will verify the same hypotheses directly on each Schmidt pair, using real combinations of measured effects for the remote frames. In both cases there is at least one remote site with a matching flag.

Write $S_p\subset H_A$ and $K_p\subset K_A$ for the conditional target and physical supports at Alice. Inverting the local isometry on its image gives isometries
\begin{equation}
 W_p^f:S_p^f\otimes\LL_{p,f}\longrightarrow K_p,
 \qquad
 K_p=\bigoplus_{f=\pm}\ran W_p^f .
 \label{eq:emb}
\end{equation}
Indeed, tracing out another site eliminates the cross terms in Eq.~\eqref{eq:pure}. The extracted local marginal in sector $f$ is the normalized target marginal, conjugated when $f=-$, tensored with a positive auxiliary operator $\sigma_{p,f}$ of trace equal to the sector weight. Put $\LL_{p,f}=\supp\sigma_{p,f}$ and omit sectors with zero weight. The support of the marginal is exactly the range of the local isometry on $K_p$, proving Eq.~\eqref{eq:emb}. When a smaller target is expressed in its own basis, embed it in $H_A$ by the chosen basis map in sector $+$ and its conjugate in sector $-$. This keeps one ambient convention throughout the recursion.

\subsection{Remote probes and zero probabilities}

Let $Q$ be one of the additional physical outcomes at Alice, labelled by a setting and a result. Write $D$ for the compression of its target effect to $S_p$. The following identity will be used even when $D^2\ne D$. For every $v\in S_p$,
\begin{align}
 \bra v D\ket v &=\tr(Q\mu_{p,v}), \nonumber\\
 \mu_{p,v}&=\sum_f W_p^f
       \bigl(\pr{v^f}\otimes\sigma_{p,f}\bigr)W_p^{f\dagger}.
 \label{eq:probe}
\end{align}
To derive it write the normalized conditional target on the factor as $\sum_i t_i\ket{i}\ket{a_i}$ in Schmidt form across Alice and the remaining sites of this factor. The $t_i$ are positive. For $v=\sum_i v_i\ket{i}$ the vector
\[
 \ket{r_v}=\sum_i\frac{\bar v_i}{t_i}\ket{a_i}
\]
satisfies $(\id\otimes\bra{r_v})\sum_i t_i\ket{i}\ket{a_i}=v$. Expand $\pr{r_v}$ over the reals in products of the remote frame projectors. The tensor products span because a real basis of Hermitian matrices on each factor gives a real basis of Hermitian matrices on their tensor product. The expansion is a linear combination of separate Bell entries. It need not be a positive combination or a measurement executable jointly by the remote sites.

On the conditional support the remote physical combination acts as $\pr{r_v}$ or its conjugate and preserves the flags. In the conditional expectation with $Q$, the remote flags remove the cross terms even if $Q$ mixes sectors at Alice. Each surviving term leaves $\pr{v^f}$ at Alice and the same auxiliary marginal as before. This proves Eq.~\eqref{eq:probe}. In particular $\tr\mu_{p,v}=\|v\|^2$. We may also take real combinations on Alice's side. The linear identity requires no positivity of that combination. We use positivity only on the support of the probe when inferring a kernel below.

To determine the action of an individual outcome, take $Q$ to be a single physical projection again. If $v\in\ker D$, then $\tr(Q\mu_{p,v})=\|Q\sqrt{\mu_{p,v}}\|_{\rm HS}^2=0$. Faithfulness of $\sigma_{p,f}$ on its support gives
\begin{equation}
     QW_p^f(v^f\otimes z)=0
       \quad(z\in\LL_{p,f},\ v\in\ker D).
 \label{eq:kernel}
\end{equation}
The conclusion concerns the full physical output, including any component outside $K_p$.

\paragraph{Sharp compression.}
If $D$ is a projection, apply Eq.~\eqref{eq:kernel} to $\id-Q$ on $\ran D$. Together the two kernels give
\begin{equation}
 QW_p^f=W_p^f(D^f\otimes\id).
 \label{eq:sharp}
\end{equation}

\paragraph{A ray in the larger target space.}
If the target outcome is $P_u=\pr{u}$ for a unit $u\in H_A$, the kernel in $S_p$ is $S_p\cap u^\perp$. By linearity there is a map $A_{u,p,f}$ satisfying
\begin{equation}
 Q_uW_p^f(v^f\otimes z)
    =\ip{u^f}{v^f} A_{u,p,f}z ,\qquad v\in S_p.
 \label{eq:rankone}
\end{equation}
Take the map to be zero when $u\perp S_p$. Otherwise evaluate the left side at a fixed vector with overlap one. The range lies in $\ran Q_u$ and may extend outside $K_p$. Equation~\eqref{eq:rankone} contains no assumption that $Q_u$ preserves a proper conditional support.

\section{Compatibility on a common direction}\label{sec:line}

Take two conditional descriptions $p,q$ at the same site, called the parent and the child. They may come from conditioning on different parties. We first locate a common direction without resolving the signs, and then compare the two decompositions by sign. Let $b$ be a unit vector of $S_p\cap S_q$ and put
\[
 D_p^f(b)=W_p^f(b^f\otimes\LL_{p,f}),\qquad
 D_p(b)=\bigoplus_f D_p^f(b),
\]
with the same notation for $q$. The hypothesis on the physical device is
\begin{equation}
                   D_p(b)\subseteq K_q .
 \label{eq:physical}
\end{equation}
The target intersection alone does not imply this inclusion. For the construction of Appendix~\ref{sec:induction}, it follows from Eq.~\eqref{eq:survive} and a marginalization. We also assume that both supports have dimension at least two on the target side and that the child $q$ has a certified Alice frame with separately labelled ambient rank-one outcomes.

\subsection{Locating the line in the child}

Expand $\id_{S_q}-P_b$ as a real linear combination of the child's frame projectors. Extended by zero, that combination is $\Pi_{S_q}-P_b$ on $H_A$. Write $Z$ for the same combination of physical outcomes. On $K_q$ it is a projection with kernel $D_q(b)$. Its expectation in Eq.~\eqref{eq:probe} for $p$ and $v=b$ is zero, using the Alice labels of $q$ with the remote measurements of $p$. Since $\supp\mu_{p,b}=D_p(b)\subseteq K_q$, positivity on $K_q$ gives
\begin{equation}
                           D_p(b)\subseteq D_q(b).
 \label{eq:locate}
\end{equation}
This inference uses positivity of $Z$ only on $K_q$. Neither the value of the sign nor a separate measurement of $P_b$ is required.

\subsection{Eliminating the opposite sign}

We show $D_p^f(b)\perp D_q^{-f}(b)$. First work with $f=+$ and fix arbitrary auxiliary vectors $z\in\LL_{p,+}$, $z'\in\LL_{q,-}$. Define
\[
 v_x=W_p^+(x\otimes z),\qquad w_u=W_q^-(\bar u\otimes z'),
 \qquad L(x,u)=\ip{w_u}{v_x}.
\]
The overlap $L$ is complex bilinear. The conjugation of $u$ in the child is cancelled by taking the bra. For matching signs the second argument would be antilinear. This is where the two signs matter.

For a child frame vector $u$, the physical projection with that child input and outcome fixes $w_u$ by its certified action on $K_q$. Equation~\eqref{eq:rankone} in the parent implies $L(x,u)=c_u\ip u x$ for all $x\in S_p$. For unit $s\in S_p\cap b^\perp$ eliminate $c_u$ without division,
\begin{equation}
          \ip u b L(s,u)=\ip u s L(b,u).
 \label{eq:diagonal}
\end{equation}
With $P_u=\pr u$, the two sides are $L(s,P_u b)$ and $L(b,P_u s)$, respectively. They are linear in $\pr u$. The frame spans the Hermitian operators on $S_q$, so Eq.~\eqref{eq:diagonal} holds for every $u\in S_q$, also unnormalized. We extend an identity, without assuming any unmeasured physical outcome.

For unit $t\in S_q\cap b^\perp$ set $\kappa=\ip t s$, $G=L(b,b)$ and $D=L(s,t)$. Substituting $u=b+\eta t$ for $|\eta|=1$ gives
\begin{equation}
 L(s,b)+\eta D=\bar\eta\,\kappa G+\kappa L(b,t).
 \label{eq:four}
\end{equation}
Subtract the equations for $1,-1$ and then for $\ii,-\ii$. They give $D=\kappa G$ and $D=-\kappa G$. Thus $D=0$ and $\kappa G=0$. If any such $s,t$ have nonzero overlap, $G=0$. In particular one can choose $s=t$ when the supports share a second independent direction.

\subsection{Orthogonal directions away from the line}

Suppose instead that every such $\kappa$ is zero. Choose one $s,t$ as above. The triple $s,b,t$ is orthonormal and the preceding calculation still gives $\ip{w_t}{v_s}=0$. One can also check this orthogonality directly. The sum of the active outcomes of a child basis fixes $w_t$. Each summand kills $v_s$ by Eq.~\eqref{eq:kernel}, since $s\perp S_q$. The outcome for $S_q^\perp$ is excluded from this sum.

Use one measurement with rays
\begin{equation}
 u_k=(\omega^{-k}s+b+\omega^k t)/\sqrt3,\qquad
       \omega=e^{2\pi\ii/3},\qquad k=0,1,2,
 \label{eq:triple}
\end{equation}
and the orthogonal complement of their span if needed. Use the very same projections $Q_k$ in both descriptions. The complement kills each of $v_s,v_b,w_b,w_t$ by Eq.~\eqref{eq:kernel}. Equation~\eqref{eq:rankone} gives
\[
 Q_kv_s=\omega^k Q_kv_b,\qquad Q_kw_t=\omega^k Q_kw_b .
\]
The phases are equal because the second description has the opposite sign. Resolving the inner product in this one physical measurement gives
\begin{equation}
  0=\ip{w_t}{v_s}
    =\sum_k\ip{Q_kw_t}{Q_kv_s}
    =\sum_k\ip{Q_kw_b}{Q_kv_b}=\ip{w_b}{v_b}.
 \label{eq:opposite}
\end{equation}
For $f=-$ repeat the argument in conjugate coordinates. The two phase ratios in the last case are both $\omega^{-k}$. This proves the desired orthogonality for either order of the signs.

\subsection{What passes to the next test}

Combining this orthogonality with Eq.~\eqref{eq:locate} gives $D_p^f(b)\subseteq D_q^f(b)$. The maps $B_{p,f}z=W_p^f(b^f\otimes z)$ and $B_{q,f}$ defined analogously are isometries. Their ranges are nested, so $J_f=B_{q,f}^\dagger B_{p,f}$ obeys $J_f^\dagger J_f=\id$ and
\begin{equation}
       W_p^f(b^f\otimes z)=W_q^f(b^f\otimes J_f z)
       \quad\text{for every }z\in\LL_{p,f}.
 \label{eq:injection}
\end{equation}
Every auxiliary vector of the parent can now be used in the child with the same sign. Extra auxiliary directions in the child need never be identified with a parent vector.
\section{From a common direction to a single local isometry}\label{sec:extraction}

\subsection{Extension from a spanning family of subspaces}

\noindent\emph{Proof of Proposition~\ref{prop:compat}.}
Fix a starting test $p$. For every $i\in\mathcal R(p)$ other than $p$, choose an incoming edge on a shortest directed path from $p$ to $i$. Following the chosen predecessors strictly decreases the distance to $p$, so these edges give a rooted tree. Discarding the other comparisons loses no subspace. Every edge carries a direction $b$ and the injection of Eq.~\eqref{eq:injection}, which follows directly from the same-sign inclusion. For this fixed start the second condition of Eq.~\eqref{eq:two-spans} reads
\begin{equation}
                    \sum_i S_i=H_A .
 \label{eq:targetcover}
\end{equation}
Fix a sign $f$ of nonzero weight at $p$. Compose the injections along the path to $i$ to get
\[
  W_i:S_i^f\otimes\LL\longrightarrow K_A,\qquad \LL=\LL_{p,f}
\]
by restricting Eq.~\eqref{eq:emb} to the transported copy of $\LL$. At each link the two maps agree on $b^f\otimes\LL$.

Use a frame $\FF$ on $H_A$ common to all starts, with no ray orthogonal to any selected $b$. An outcome carries both labels $(\BB,u)$, basis and vector. Two inputs containing the same ray may have different physical projections on an unoccupied summand.

Apply Eq.~\eqref{eq:rankone} with the same physical projection $Q_{\BB,u}$ to both descriptions at a link. By Eq.~\eqref{eq:injection} their vectors for $b^f\otimes z$ coincide. The scalar $\ip{u^f}{b^f}$ is common and nonzero, so the two coefficient maps agree on $\LL$. Write $A_{\BB,u}$ for the common map at fixed $p,f$.

For every basis $\BB$ of this frame define a linear map on $H_A^f\otimes\LL$ by
\begin{equation}
 V_{\BB}(x\otimes z)=\sum_{u\in\BB}\ip{u^f}{x} A_{\BB,u} z .
 \label{eq:v}
\end{equation}
On $S_i^f\otimes\LL$ it equals $\sum_{u\in\BB}Q_{\BB,u}W_i=W_i$. In particular its range is in $K_A$ by Eq.~\eqref{eq:targetcover}. All bases therefore give the same map $V$. This proves consistency even when the subspaces have linear relations beyond the lines used for comparison. Within one basis, $Q_{\BB,u}A_{\BB,v}=\delta_{uv}A_{\BB,v}$ by projectivity and the range statement after Eq.~\eqref{eq:rankone}. Applying $Q_{\BB,u}$ to Eq.~\eqref{eq:v} now gives
\begin{equation}
            Q_{\BB,u}V=V(P_u^f\otimes\id)\qquad(\BB\in\FF,\ u\in\BB).
 \label{eq:frame}
\end{equation}

Equation~\eqref{eq:targetcover} concerns the target at a fixed start. For the physical space we let the starting test and sign vary, and require
\begin{equation}
                    \sum_{p,f}\ran V_{p,f}=K_A .
 \label{eq:devicecover}
\end{equation}
For $i=p$, the transported copy is the original sign sector. Thus $\sum_f\ran V_{p,f}$ contains $K_p$ for each $p$. The first condition of Eq.~\eqref{eq:two-spans} proves Eq.~\eqref{eq:devicecover}. The sum need not be direct. By Eq.~\eqref{eq:frame} every $Q_{\BB,u}$ leaves $K_A$ invariant. We suppress fixed basis labels.

\subsection{Choosing the frame}\label{sec:choice}

In dimension $d\ge2$ choose an orthonormal basis $e_0,\ldots,e_{d-1}$. Use this basis and, for every $j<k$, the two bases obtained by replacing $e_j,e_k$ with
\[
        (e_j\pm e_k)/\sqrt2
        \qquad\text{or}\qquad
        (e_j\pm\ii e_k)/\sqrt2 .
\]
The projector differences span the two Hermitian off-diagonal directions for each pair, while the coordinate projections span the diagonal. After all comparison lines have been selected, rotate this entire collection by one unitary and denote the resulting coordinates again by $e_j$. For each ray and each line the rotations making them orthogonal have Haar measure zero. A single rotation avoids all finitely many such conditions. This requirement concerns ideal rays and can be met before any device is used.

In the bipartite construction of Appendix~\ref{sec:pair} the linking lines are Schmidt coordinates. For $d\ge3$ include also the Fourier basis of the \emph{Schmidt} coordinates, with its original input label. Each of its rays already has overlap of modulus $1/\sqrt d$ with every linking line. This basis compares the adjacent pairs and need not be rotated with the other bases.

\subsection{Coherent reset and the conjugation flag}

We use a controlled exchange of levels as in the extraction of Schmidt pairs~\cite{cgs}. The same circuit reads the sign in all dimensions. It uses only the local frame projections. In a recursive call, take complete projective measurements on the dilated device, using the temporary grouping of null outside outcomes in Appendix~\ref{sec:setup}. This does not change their action on the current support. The original separate labels remain available for comparisons outside this call.

Let $Q_j$ be the coordinate projections and $X_0=\id$. For $j>0$ define $X_j$ by assigning $-1$ to the outcome $(e_0-e_j)/\sqrt2$ of the real basis for $0,j$ and $+1$ to every other outcome. Define $Y$ in the imaginary basis for $0,1$ by assigning $-1$ to $(e_0-\ii e_1)/\sqrt2$ and $+1$ elsewhere. These are reflections on the entire device. Put
\begin{equation}
 U=-\ii X_1 Y,\qquad B_g=(\id+gU)/2,\qquad g=\pm1 .
 \label{eq:signread}
\end{equation}
Even when the reflections fail to anticommute, $U$ is unitary, giving $\sum_g B_g^\dagger B_g=\id$. No projectivity of the $B_g$ is needed. Define
\begin{align}
 T&=\sum_{j=0}^{d-1}\sum_{g=\pm1}\ket{j,g}\otimes B_g X_j Q_j ,
 \label{eq:circuit}\\
 T^\dagger T&=\sum_j Q_j X_j^\dagger\left(\sum_g B_g^\dagger B_g\right)X_j Q_j
              =\sum_j Q_j=\id .\nonumber
\end{align}
This is a single isometry on the entire device, independent of the conditional label and of all unknown auxiliary spaces.

To see its action, fix any $V=V_{p,f}$ from Eq.~\eqref{eq:frame} and abbreviate $v_j=V(e_j^f\otimes z)$. That equation gives $Q_k v_j=\delta_{kj}v_j$ and $X_j v_j=v_0$. The exchange is real in these coordinates and resets both sectors in the same way. The imaginary basis gives $Yv_0=f\ii v_1$, hence $Uv_0=fv_0$. Thus $B_gv_0=\delta_{gf}v_0$ and
\begin{equation}
       TV(e_j^f\otimes z)=\ket{j,f}\otimes V(e_0^f\otimes z).
 \label{eq:output}
\end{equation}
The residual vector carries no record of $j$. The argument applies to each image without assuming different images are orthogonal.

Finally send $\ket{j,f}$ to $e_j^f\otimes\ket f$ by a controlled change of basis. This unitary uses the already fixed bases and does not conjugate an unknown input vector. Denote the resulting isometry by $\Phi_A$. Equations~\eqref{eq:frame} and \eqref{eq:output} give $\Phi_A Q_u=P_u^{\flag}\Phi_A$ on each image and hence on all of $K_A$ by Eq.~\eqref{eq:devicecover}. The flag projections preserve the image of $K_A$ because it is spanned by definite-sign vectors. One full-space isometry works on every image, with no input from a remote site.\hfill$\square$
\section{Bipartite states with an arbitrary Schmidt spectrum}\label{sec:pair}

The two-site case must supply local frames including imaginary directions. We use neighbouring Schmidt pairs~\cite{cgs} and tilted Bell tests~\cite{bamps}. Related three-axis tests recover the Pauli observables up to conjugation~\cite{woodhead}. Two tilted tests constrain the two flips relative to the coordinate axis. The angle between the flips is a further constraint. We derive it from a bisector setting and a cross correlation, keeping track of the support at each step.

\subsection{Common support of the settings for a Schmidt pair}

Use Schmidt bases $h_j$ at either end, with the site understood, and write $\psi=\sum_{j=0}^{d-1}a_j\ket{h_j,h_j}$, where $a_j>0$ and $\sum_j a_j^2=1$. Let $P_j^A,P_j^B$ now denote the physical coordinate projections of this measurement. Zero mismatches and the marginals of the coordinate measurements imply
\begin{equation}
        P_j^A\Psi=P_j^B\Psi=a_j\Psi_j,\qquad \|\Psi_j\|=1 .
 \label{eq:coordinate}
\end{equation}
At each site the coordinate supports $K_j$ of $\Psi_j$ are mutually orthogonal. They sum to the occupied support, since tracing the other site removes the cross terms.

For each consecutive pair $j,j+1$ ($0\le j\le d-2$) use the two-dimensional settings below, with the outside outcome separate when $d>2$. For any Alice setting on this pair, let $G$ be the sum of its two active physical projections. Its binary membership test agrees perfectly with the corresponding test on Bob's coordinate. Hence
\[
 G\Psi=(P_j^B+P_{j+1}^B)\Psi .
\]
Multiplying by the opposite coordinate $P_k^B$ gives $G\Psi_k=\mathbf{1}_{\{j,j+1\}}(k)\Psi_k$. The analogous identities hold with the sites exchanged. By Eq.~\eqref{eq:supp}, on the occupied support $G$ acts as the sum of the two matching coordinate projections. Each active projection kills all inactive supports. Thus the statistics of all settings of this pair restrict to the same normalized vector
\begin{equation}
 \chi=(a_j\Psi_j+a_{j+1}\Psi_{j+1})/\sqrt{w},
 \qquad w=a_j^2+a_{j+1}^2 .
 \label{eq:pair}
\end{equation}
In particular if $Q_A$ is any further outcome and $C_B$ a real combination of active Bob projections or the two matching coordinate projections, then
\begin{equation}
 \bra{\Psi}Q_A C_B\ket{\Psi}=w\bra{\chi}Q_A C_B\ket{\chi}.
 \label{eq:active}
\end{equation}
Both the bra and the ket on inactive coordinates drop out by Hermiticity and commutation across the two sites. No invariance of the active space under $Q_A$ was used. The same holds for an arbitrary Bob outcome. The coordinate sum supplies the identity term on the block. This is how the probes in Eq.~\eqref{eq:probe} are obtained for settings such as a Fourier basis that have no pair label.

\subsection{Tilted tests with the same coordinate}

Write $\chi=a\chi_0+b\chi_1$ using the two normalized coordinate vectors of Eq.~\eqref{eq:pair}, with $a,b>0$, $a^2+b^2=1$. Here $a,b$ denote the two normalized Schmidt amplitudes. Set
\[
 s=2ab,\qquad c=a^2-b^2,\qquad
 \rho_0=\frac{1}{\sqrt{1+s^2}},\quad \nu=s\rho_0,\quad \gamma=2c\rho_0 .
\]
On this two-dimensional target plane Bob uses the two flips $X,-Y$ and his coordinate $Z$. Alice uses $\rho_0 Z\pm\nu X$, $\rho_0 Z\pm\nu Y$ and the bisector $(X+Y)/\sqrt2$, besides her coordinate. Here $X,Y,Z$ are the usual Pauli matrices in the two local Schmidt bases. These choices give seven inputs beyond the two coordinate settings, five on Alice's side and two on Bob's.

For the operator calculations on $\chi$, assign any outside outcome to the positive binary outcome to make a full-space reflection. For the coordinate reflection use $+1$ on the first coordinate and $-1$ on the second. This does not change the vectors on $\chi$ by the preceding paragraph. All uses of Eq.~\eqref{eq:active} refer to the original active labels. Write $Z$ for Bob's physical coordinate reflection, $S$ for either physical flip and $B_\pm$ for the two corresponding Alice reflections. Let
\[
 H=\tfrac12(B_++B_-),\qquad D=\tfrac12(B_+-B_-).
\]
The data give the tilted Bell expression
\begin{equation}
 M=\gamma Z+2ZH+2SD,\qquad \langle M\rangle_\chi=4\rho_0 .
 \label{eq:tilt}
\end{equation}
Indeed $\gamma c+2\rho_0+2\nu s=4\rho_0$ for both settings, with $\langle Y\otimes(-Y)\rangle=s$ on the target pair.

We include the saturation argument. Define
\[
 C=\tfrac12\{Z,S\},\qquad p=\frac{4-\gamma^2}{8}=\nu^2>0,\qquad
 N=\frac{M^2-(4+\gamma^2)\id}{4}.
\]
Using $H^2+D^2=\id$ and $\{H,D\}=0$, expansion gives
\begin{align}
 N&=\gamma H+\gamma CD+[Z,S]HD ,\nonumber\\
 N^2&=\gamma^2\id+(\id-C^2)\big[(4-\gamma^2)D^2-4D^4\big],\nonumber\\
 \frac{(4+\gamma^2)^2}{16}\id-N^2
    &=4p^2 C^2+4(\id-C^2)(D^2-p\id)^2 .
 \label{eq:tiltsquare}
\end{align}
For the second line, $C$ commutes with $Z,S$, the three terms in $N$ anticommute pairwise, $[Z,S]^2=4(C^2-\id)$ and $(HD)^2=-H^2D^2$. Since $C$ is a contraction and the sites commute, the right side is positive. Thus $\|N\|\le(4+\gamma^2)/4$ and $\|M\|^2\le 8+2\gamma^2=16\rho_0^2$. Equality of the expectation in Eq.~\eqref{eq:tilt} implies $M\chi=4\rho_0\chi$. Both positive summands in Eq.~\eqref{eq:tiltsquare} must then annihilate $\chi$. The first gives $C\chi=0$ and the second gives $(D^2-p\id)\chi=0$ because $[C,D]=0$.

By Eq.~\eqref{eq:supp} the two local supports lie in the respective kernels. The kernels are invariant under $Z,S$ and $B_\pm$, respectively, since $C$ commutes with $Z,S$ and $D^2$ with $B_\pm$. On these kernels $Z,S$ are anticommuting reflections, as are $Z'=H/\rho_0$ and $R=D/\nu$. There
\[
      M=2\rho_0\big(ZZ'+cZ+sSR\big).
\]
Both $ZZ'$ and $cZ+sSR$ are reflections, using $c^2+s^2=1$. Each must fix $\chi$. The first equality and the coordinate match identify $Z'$ with Alice's coordinate reflection on her occupied block. Project the second equality with the full spectral projections $(\id\pm Z)/2$. By anticommutation $S\chi_l$ lies in the opposite $Z$ eigenspace to $\chi_l$. We need no prior invariance of the occupied block under $S$. This gives
\[
 sb\,SR\chi_1=(1-c)a\chi_0,\qquad
 sa\,SR\chi_0=(1+c)b\chi_1 .
\]
Since $1+c=2a^2$ and $1-c=2b^2$, this implies $SR\chi_l=\chi_{1-l}$. Both orders of the Schmidt weights, including equal weights, are covered.

In particular $R\chi_l=S\chi_{1-l}$. Alice's support on the left is the image under $R$ of her $l$ support. On the right it is her $1-l$ support since $S$ is remote and unitary there. Both local flips therefore interchange their two coordinate supports and preserve the occupied blocks. This proves the support assertion separately for the two tests, with flips now denoted $R_i,S_i$ for $i=1,2$,
\begin{equation}
             R_i\chi_l=S_i\chi_{1-l}\qquad(l=0,1).
 \label{eq:flips}
\end{equation}

\subsection{Anticommutation from the bisector correlation}\label{sec:bisector}

Let $W$ be Alice's physical bisector reflection and let $L=(S_1+S_2)/\sqrt2$. The table gives
\begin{equation}
 \langle R_1 S_2\rangle_\chi=0,\qquad
 \langle W L\rangle_\chi=s.
 \label{eq:bisector}
\end{equation}
In the first equality $R_1$ is the difference of two tilted observables divided by $2\nu$. Thus both entries are real combinations of single-round correlations.

To see the role of the second constraint, append an auxiliary pair $(\ket{00}+\ket{11})/\sqrt2$. At either end take the two flips to be $X\otimes\id$ and $X\otimes Z$, with coordinate $Z\otimes\id$. The product of the second flips acts on the shared vector just as the product of the first flips does, since $Z\otimes Z$ fixes the auxiliary state. Both tilted maxima and the zero cross term are reproduced, yet the two flips at either site commute.

For $l=0,1$ set $z_l=\ip{S_1\chi_l}{S_2\chi_l}$. By Eq.~\eqref{eq:flips}, $z_l=\bra{\chi_{1-l}}R_1S_2\ket{\chi_l}=\bar z_{1-l}$. Bob's flip gives zero diagonal terms in the first expectation in Eq.~\eqref{eq:bisector}, leaving $s\operatorname{Re}z_l=0$. Hence $\|L\chi_l\|=1$. Similarly the second expectation equals $s\operatorname{Re}\ip{W\chi_{1-l}}{L\chi_l}$. The unit vectors attain equality in Cauchy--Schwarz with positive real inner product, so
\[
 W\chi_{1-l}=L\chi_l=\frac{R_1+R_2}{\sqrt2}\chi_{1-l}.
\]
Since $W$ commutes with $L$, we have $L^2\chi_l=\chi_l$. Thus $\{S_1,S_2\}=0$ on Bob's occupied block. On Alice's occupied block, $W$ agrees with the support-preserving sum $(R_1+R_2)/\sqrt2$. Its square gives $\{R_1,R_2\}=0$ there. The first expectation alone only constrains the average cross term.

\subsection{Pauli representations and the relative sign}

Identify each coordinate-one space with coordinate zero using $R_1,S_1$. In these coordinates $\chi_l=\ket{l,l}\xi$ with the same residual vector for both $l$, by Eq.~\eqref{eq:flips}. This vector contains the reference. The first flips are $X\otimes\id$. The second flips anticommute with the coordinate reflection, so are off-diagonal with lower-left unitary blocks $U_A,U_B$. Anticommutation with $X$ gives $U_A^\dagger=-U_A$ and $U_B^\dagger=-U_B$. Put $D_A=-\ii U_A$ and $D_B=\ii U_B$. These auxiliary reflections satisfy
\[
 R_2=Y\otimes D_A,\qquad S_2=-Y\otimes D_B,\qquad
                         D_A\xi=D_B\xi .
\]
The last equality follows by applying Eq.~\eqref{eq:flips} with $i=2,l=0$. Splitting $\xi$ into joint eigenspaces leaves only matching signs and keeps their coherence. Together with the Schmidt amplitudes, this gives Eq.~\eqref{eq:emb} and the corresponding remote Pauli frame. Alice's $R_i$ are supported linear combinations of tilted observables. Bob's $Y$ direction is $-S_2$. The sum of the two coordinate outcomes supplies the identity on the active space. Hence Eq.~\eqref{eq:active} supplies the full probe identity for either party on this pair. All local Schmidt basis changes use their conjugates in the negative sector.

\subsection{One Fourier basis compares every neighbouring pair}

Return to the notation for directions in Appendix~\ref{sec:line}. For $d\ge3$ consider two consecutive planes with coordinates $s=h_{j-1}$, $b=h_j$, $t=h_{j+1}$. Both descriptions of the line $b$ before the sign split are exactly $K_j$, by Eq.~\eqref{eq:coordinate}. The physical vectors on $s$ and $t$ are orthogonal because they lie in different coordinate supports.

Use the same Schmidt Fourier measurement on this site for every $j$, with $u_k=d^{-1/2}\sum_l\omega_d^{lk}h_l$ and $\omega_d=\exp(2\pi\ii/d)$. The ratios $\ip{u_k}{s}/\ip{u_k}{b}$ and $\ip{u_k}{t}/\ip{u_k}{b}$ are $\omega_d^k$ and $\omega_d^{-k}$. For opposite signs the two ratios agree after conjugating the second. Equation~\eqref{eq:rankone} and the resolution of the physical inner product as in Eq.~\eqref{eq:opposite}, now with all $d$ outcomes, show that the opposite-sign copies of $b$ are orthogonal. Reversing both signs gives the other orthogonality. The two decompositions of $K_j$ therefore agree sector by sector. In Eq.~\eqref{eq:injection} the injections are onto.

Every plane can serve as a starting test, since the comparisons are onto in both directions. The planes span the ideal space and their physical supports span $\bigoplus_j K_j$. Surjectivity ensures the transported copies include every block sector. The frame in Appendix~\ref{sec:extraction} meets every linking line and includes this same Fourier input. In dimension two a single block suffices, and Eq.~\eqref{eq:sharp} fixes the full frame directly. Applying Proposition~\ref{prop:compat} to each site now gives one isometry with the required frame action. Appendix~\ref{sec:closure} turns these two local conclusions into the bipartite assertion of Theorem~\ref{thm:full}.
\section{Conditional subspaces for multipartite states}\label{sec:induction}

Following the use of conditional projections in multipartite self-testing~\cite{projections2018,qubits}, we induct on the size of a genuinely entangled factor. The two-site frame construction is in Appendix~\ref{sec:pair}. Assume the state, frame and measurement assertions of Theorem~\ref{thm:full} for smaller genuinely entangled factors. When such a factor is part of a product, test its marginal and include the other systems in the purification. No independence of devices, flags or sources is inferred.

Fix a site $A$ in a factor of size $n\ge3$. Choose two other sites $B,C$ and denote the remaining list, including $A$, by $R$. We group the sites in $R$ only in the linear algebra. They make separate measurements. For each $y$ we shall prove the target spanning condition~\eqref{eq:targetcover}. To obtain the physical spanning condition~\eqref{eq:devicecover} we shall use all $y$.

\subsection{Genuine entanglement and maximal rank}

For a Charlie bra $\bra y$ define the unnormalized parent and a linear map on Bob's dual space by
\begin{equation}
 \ket{\psi_y}=\bra{y}_C\ket{\psi},\qquad
 M_y:H_B^*\longrightarrow H_R,\qquad
       M_y\bra x=\bra{x}_B\bra{y}_C\ket{\psi} .
 \label{eq:my}
\end{equation}
We choose an orthonormal basis at Charlie such that for \emph{every} $y$ in the basis the vector $\psi_y$ is genuinely entangled on $B,R$, and $M_y$ has maximum rank $r$ over all Charlie bras.

We adapt the localization argument of Zwerger \emph{et al.}~\cite{zwerger} to impose both conditions. For any nontrivial cut of the remaining sites, the coefficient matrices of $\psi_y$ form a linear space as the bra varies. If all matrices had rank at most one, every nonzero member would share a left or a right factor with a fixed nonzero member. Otherwise their sum would have rank two. Two members sharing only different factors with the fixed one would also sum to rank two. There is thus a common left factor or a common right factor throughout. Restoring Charlie's index would separate this factor from the rest of $\psi$, contrary to genuine entanglement. Some two-by-two minor for each cut is therefore a nonzero polynomial in Charlie's bra coordinates. Similarly, a maximal minor of $M_y$ is nonzero somewhere. Their finitely many zero sets have measure zero on the unit sphere. Each column of a Haar-distributed basis avoids all of them almost surely, so all columns do so simultaneously. This existence argument concerns the target. The basis is fixed before the experiment.

\subsection{Spanning the target support}

For fixed $y$ choose any orthonormal basis $x_1,\ldots,x_r$ of $S_B(\psi_y)$. Include a Bob setting with the outcomes
\[
      P_{x_1},\ldots,P_{x_r},\quad
      \id_{H_B}-\Pi_{S_B(\psi_y)}
\]
omitting the last projection if zero. Keep the last label separate even though it has zero probability in the parent. With $\bra{x_i}$ from this one setting put
\begin{equation}
 \ket{\chi_i}=\bra{x_i}_B\ket{\psi},\qquad
 \ket{\varphi_i}=\bra{y}_C\ket{\chi_i}=M_y\bra{x_i}\ne0.
 \label{eq:child}
\end{equation}
The child $\chi_i$ is conditioned on Bob alone. Here $y$ indexes a choice of Bob's setting fixed in advance, independent of Charlie's actual input and outcome. The complement can have weight in this unconditional Bob measurement. Merging it with $P_{x_i}$ could destroy the rank-one premise of Eq.~\eqref{eq:child}.

We claim
\begin{equation}
       M_z\ker M_y\subseteq\ran M_y\quad\text{for every Charlie bra }\bra z .
 \label{eq:maximal}
\end{equation}
The kernel consists of bras vanishing on $S_B(\psi_y)$, because $\|M_y\bra{x}\|^2=\bra{x}\rho_B(\psi_y)\ket{x}$. Hence $M_y\bra{x_i}$ are $r$ independent columns. If $M_z\ell$ for some $\ell\in\ker M_y$ were outside their span, these columns and $M_z\ell$ would remain independent after replacing the first $r$ by $(M_y+tM_z)\bra{x_i}$ for sufficiently small $t$. For nonzero $t$, the last column times $t$ is $(M_y+tM_z)\ell$. This contradicts maximal rank. Rescaling a nonzero bra to unit norm does not change the rank.

Every Bob bra is a sum of a combination of the $\bra{x_i}$ and a kernel bra. By Eq.~\eqref{eq:maximal} all the double contractions at Bob and Charlie lie in the span of $M_z\bra{x_i}$ over $i,z$. Contracting further against bras on $R\setminus\{A\}$ yields
\begin{equation}
                         H_A=\sum_{i=1}^r S_A(\chi_i).
 \label{eq:coverind}
\end{equation}
Indeed all partial contractions against the complement of $A$ span the support of its marginal. The extra bras used to prove this linear identity are not measurement settings.

Let $p$ denote the normalized parent and put $S_p=S_A(\psi_y)$. Keep only the children whose $S_q=S_A(\chi_i)$ are not contained in $S_p$. Together with $S_p$ they satisfy Eq.~\eqref{eq:targetcover}, even if none is kept. For each retained child
\begin{equation}
        0\ne T_i=S_A(\varphi_i)\subseteq S_p\cap S_q .
 \label{eq:t}
\end{equation}
Since $T_i\ne0$ and $S_q\nsubseteq S_p$, the child support $S_q$ has dimension at least two. The induction hypothesis therefore applies to the child's genuinely entangled factor containing $A$. Only this factor is needed. Its Alice support is $S_q$. The other sites may be traced out, with their physical systems kept in the purification. This argument does not require $\chi_i$ or $\varphi_i$ to be genuinely entangled. For three sites $T_i$ is one-dimensional.

\subsection{Auxiliary support of a joint outcome}

Write $Y_y$ for Charlie's physical projection and $X_i$ for the projection of the specified Bob setting, with $y$ implicit. For this step $\Psi$ is the normalized physical input of the current test, before conditioning on $y$ or $x_i$. The two tests have a common physical event with unnormalized vector
\[
                    \Omega=X_iY_y\Psi=Y_y X_i\Psi .
\]
Use the induction hypothesis on $Y_y\Psi/\|\psi_y\|$ with the normalized parent target. The action of $X_i$ in the parent follows from Eq.~\eqref{eq:sharp} at Bob, because $P_{x_i}$ is sharp on $S_B(\psi_y)$. In each sector this action leaves the auxiliary system untouched. Consequently
\begin{align}
 \rho_A(\Omega)
   &=\sum_f W_p^f\bigl(\rho_A(\varphi_i^f)\otimes\sigma_{p,f}\bigr)
                       W_p^{f\dagger},\label{eq:marginal}\\
 \supp\rho_A(\Omega)&=
       \bigoplus_f W_p^f\bigl(T_i^f\otimes\LL_{p,f}\bigr).
 \label{eq:survive}
\end{align}
To see the normalization, in sector $f$ the projected normalized target is
$\ket{x_i^f}_B\otimes\varphi_i^f/\|\psi_y\|$. The factor $\|Y_y\Psi\|^2=\|\psi_y\|^2$ cancels the denominator in the density matrix. Bob retains his flag under $X_i$, so the trace over Bob removes the cross terms between signs even for a two-site parent. In Eq.~\eqref{eq:marginal} sector $f$ has weight $\|\varphi_i\|^2\tr\sigma_{p,f}$. The total weight is the joint probability $\|\varphi_i\|^2$. Conditional on $y$, the probability of $x_i$ is $\|\varphi_i\|^2/\|\psi_y\|^2$ in every occupied sector. Equation~\eqref{eq:survive} retains the full auxiliary support, which a nonzero joint probability alone would not imply.

On the child side we have
\[
 \rho_A(\Omega)\le\sum_{y'}\rho_A(Y_{y'}X_i\Psi)=\rho_A(X_i\Psi).
\]
In this sum $y$ in the label of Bob's setting stays fixed as Charlie's outcome $y'$ varies. It follows that $D_p(b)\subseteq K_q$ for \emph{any} unit $b\in T_i$. This proves Eq.~\eqref{eq:physical}. The calculation locating $b$ in the child then uses the child's Alice outcomes with the parent's remote frames. It can use a Bob frame input different from the switching input $X_i$. Equations~\eqref{eq:marginal} and \eqref{eq:locate} concern different entries of the table. The support inclusion lets us combine the conclusions of the two computations without measuring two settings at Bob in a single run.

\subsection{Spanning the physical support}

For each retained child choose one $b$ and use the phase comparison of Appendix~\ref{sec:line}. Add Eq.~\eqref{eq:triple} as a measurement only when all directions perpendicular to $b$ in the two supports are mutually orthogonal. Equation~\eqref{eq:injection} now holds for every link. To check the first condition of Eq.~\eqref{eq:two-spans}, use
\begin{equation}
               \rho_A(\Psi)=\sum_y\rho_A(Y_y\Psi).
 \label{eq:sum}
\end{equation}
The parent supports together span $K_A$. Equation~\eqref{eq:sum} uses all outcomes of a single complete Charlie measurement. There is no need to sum over Bob's different settings or assume that Alice's conditional supports are disjoint.

This verifies both conditions of Eq.~\eqref{eq:two-spans}. Proposition~\ref{prop:compat} supplies the desired local isometry at Alice. Repeat with each site as centre. All the chosen labels coexist in one Bell table, and the local isometries act at different sites. The only remaining statements of the induction are the joint state and prescribed measurements.
\section{Joint certification of the state and measurements}\label{sec:closure}

\subsection{Synchronizing the flags between sites}

The local argument in Appendix~\ref{sec:pair} or~\ref{sec:induction} fixes the frame action at each site. It gives no prior constraint relating the signs at different sites. For this we return to the unconditional probabilities. First take a genuinely entangled target $\psi$ of at least two sites. We use the partial-transpose argument of \v{S}upi\'c \emph{et al.}~\cite{networks} (see also Ref.~\cite{broadcast}). Expand $P_\psi=\pr{\psi}$ in products of frame projections with real coefficients. Apply these coefficients to the corresponding unconditional Bell probabilities. Their weighted sum is $\tr(P_\psi^2)=1$.

For a flag pattern let $J$ be the sites with negative signs, and let $\tau_J$ be the unnormalized state of the target registers in that sector after tracing out all other systems. Frame operators are diagonal in the flags. Conjugation acts as transposition on each Hermitian target operator, so the same expansion in the extracted realization gives
\begin{equation}
  1=\sum_J\tr\!\left(\tau_J P_\psi^{T_J}\right),\qquad
       \tau_J\ge0,\qquad\sum_J\tr\tau_J=1 .
 \label{eq:transpose}
\end{equation}
Here $T_J$ denotes transposition on exactly the sites of $J$. This step concerns diagonal expectations and does not dephase the actual purification. A partial transpose can have negative eigenvalues. We use only its upper spectral bound.

For a nonempty proper subset $J$, write the Schmidt amplitudes across the cut as $\lambda_l>0$. In the conjugated Schmidt basis on the transposed side, the partial transpose has one-dimensional blocks $\lambda_l^2$ and exchange blocks
\[
                 \begin{pmatrix}0&\lambda_l\lambda_m\\
                            \lambda_l\lambda_m&0\end{pmatrix}
                 \qquad(l<m),
\]
as well as possible zero eigenvalues. Its largest eigenvalue is $\max_l\lambda_l^2<1$ because the cut is entangled. For the empty and full subsets the operators in Eq.~\eqref{eq:transpose} are the pure projectors onto $\psi$ and $\bar\psi$, respectively. Thus every term in
\[
                \sum_J\tr\!\left[\tau_J(\id-P_\psi^{T_J})\right]=0
\]
is nonnegative. Every nonuniform sector has vanishing weight. Within each surviving sector the joint target state is supported on the corresponding line. Lifting this statement back to the purification gives Eq.~\eqref{eq:pure} with one common flag and with unrestricted coherence between its two values.

\subsection{Prescribed outcomes, factors and the original devices}\label{sec:original}

In each surviving sector every local marginal has full support on the target space tensored with the support of its auxiliary marginal. Hence the just-proved state and frame statements supply the hypotheses of Appendix~\ref{sec:conditional} for the whole factor. Use Eq.~\eqref{eq:sharp} for each prescribed projection and its complement, with the other sites' frames used for the remote probes. This gives Eq.~\eqref{eq:pvm} for all the projections with the same isometries, including absence of leakage out of the occupied support. This completes the two-site case and the induction step for projective implementations.

For a product of genuinely entangled factors apply each result to the corresponding marginal with the rest in the reference. On disjoint extracted registers the resulting range conditions commute. Their joint range consists of the sums in Eq.~\eqref{eq:pure}. The residual vectors need not factorize. At a singleton append the known target vector and retain the original system as auxiliary. A target outcome on that one-dimensional space is zero or one. The physical projection or its complement annihilates the occupied support by its zero probability. This also handles a fully product target.

Let $K_{\rm orig}$ be the physical support before the embedding of Eq.~\eqref{eq:dilation}. For each certified outcome we have proved invariance of $JK_{\rm orig}$ under $Q$. It follows that
\[
             QJv=JJ^\dagger QJv=JMv\qquad(v\in K_{\rm orig}).
\]
Composing the projective-model isometries with $J$ therefore proves both conclusions for the original POVMs. No operation acts on the external reference. For two prescribed rank-one projections at one site, invariance of $K_a$ permits successive applications of Eq.~\eqref{eq:pvm}. In either flag sector $P_u^f P_v^f P_u^f=|\ip u v|^2P_u^f$. Injectivity of $\Phi_a$ gives $M_uM_vM_u=|\ip u v|^2M_u$ on $K_a$. This identity concerns the inferred effects. The settings are never measured sequentially. Related overlap relations have been certified by Bell inequalities~\cite{tavakoli2021mum,alves2022overlap}.

\newpage
\subsection{Collecting the inputs}\label{sec:inputs}

For clarity the recursive construction of the table in Eq.~\eqref{eq:bell} can be performed in the following order.

\begin{enumerate}
 \item Fix the prescribed local lists. Factor the target and include the settings for each entangled factor. A singleton with no prescribed input uses the trivial measurement $\{\id\}$.
 \item For two sites include the Schmidt coordinates and the seven directions per neighbouring pair of Appendix~\ref{sec:pair}. Include at each end the frame of Appendix~\ref{sec:extraction}. For $d\ge3$ the frame includes the Schmidt Fourier setting used for all adjacent comparisons.
 \item For a larger factor choose $B,C$ for each centre $A$. Include the Charlie basis in Eq.~\eqref{eq:my} and one Bob setting for each $y$ as in Eq.~\eqref{eq:child}. Use the same label for Bob's outcome in both descriptions. For each $y$ include the parent test and, for each retained $i$, the test on the child's factor containing $A$. Choose $b$ as in Eq.~\eqref{eq:t} and include the three-ray measurement of Appendix~\ref{sec:line} if required.
 \item At every site of the factor include its common frame chosen after the linking lines are known. Use fresh internal labels for distinct recursive calls and preserve the common labels wherever an outcome is compared. Extend smaller inputs by the separate outside outcome specified in Appendix~\ref{sec:setup}. All calls use projective target measurements.
 \item Take the union of the lists at each site and use their full Cartesian product, with probabilities specified by the target. For a fixed centre there are at most $\dim H_C$ parents and at most $(\dim H_C)(\dim H_B)$ candidate children at this level. The site count strictly decreases at each call. The resulting input lists are finite and fixed before any trial.
\end{enumerate}

Every conditioning event used as a denominator has positive probability. This completes the proof of Theorem~\ref{thm:full}.\hfill$\square$\hspace*{\fontdimen2\font}\par

\end{document}